\pdfoutput=1
\PassOptionsToPackage{table,dvipsnames,svgnames,x11names}{xcolor}
\documentclass[11pt,a4paper,logo]{template}

\setleftlogo[180pt]{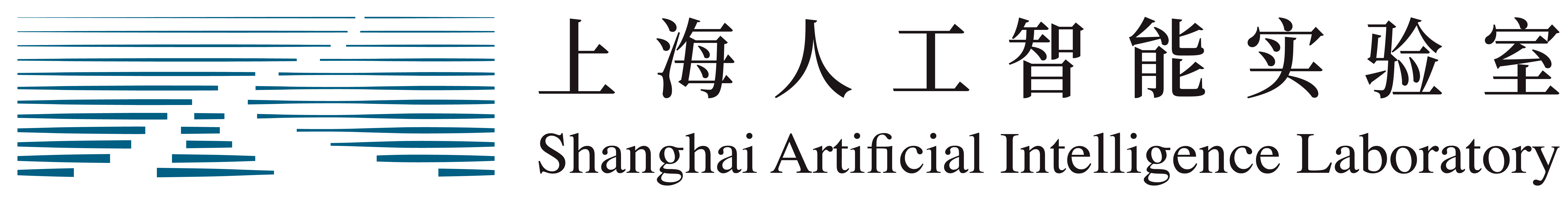}

\usepackage[numbers,square,sort&compress]{natbib}
\usepackage{placeins}
\usepackage{xurl}
\usepackage[most]{tcolorbox}
\usepackage{multirow,makecell,adjustbox}
\usepackage{xspace}
\usepackage[ruled,vlined,linesnumbered,norelsize]{algorithm2e}
\usepackage[capitalise,nameinlink]{cleveref}

\definecolor{AbstractBgColor}{HTML}{F4F7FB}
\definecolor{shlabblue}{HTML}{1B4F9C}
\definecolor{gbzink}{HTML}{232B32}
\definecolor{gbzteal}{HTML}{1A471A}
\definecolor{gbzblue}{HTML}{4477A7}
\definecolor{gbzcoral}{HTML}{D0473D}
\definecolor{gbzamber}{HTML}{9E5E10}
\definecolor{ourrow}{HTML}{EDF3FA}
\definecolor{bestgreen}{HTML}{B9D6B9}
\definecolor{secondgreen}{HTML}{DCEBDC}

\hypersetup{
  colorlinks=true,
  citecolor=shlabblue,
  linkcolor=shlabblue,
  urlcolor=shlabblue,
  pdftitle={Sci-Universe: Scaling Verifiable Scientific Environments via Trajectory Rewinding},
  pdfauthor={Yuxuan Cai, Jie Zhou, et al.}
}

\newcommand{\ourmethod}{Sci-Universe\xspace}

\newcommand{\code}[1]{\ifmmode\text{\mdseries\ttfamily\small #1}\else{\mdseries\ttfamily\small #1}\fi}

\newtcolorbox{insightbox}[1]{
  enhanced jigsaw,
  colback=AbstractBgColor, colframe=shlabblue!85!black,
  boxrule=0.75pt, arc=4pt, left=7pt, right=7pt, top=4pt, bottom=3.5pt,
  before skip=4pt, after skip=4pt, fontupper=\small,
  title={#1}, colbacktitle=shlabblue, coltitle=white, fonttitle=\scriptsize\bfseries,
  attach boxed title to top left={xshift=10pt,yshift=-2.3mm},
  boxed title style={colback=shlabblue, colframe=shlabblue, boxrule=0pt, arc=2pt,
                     left=5pt, right=5pt, top=1pt, bottom=1pt}}

\newcommand{\bestcell}[1]{\cellcolor{bestgreen}\textbf{#1}}
\newcommand{\secondcell}[1]{\cellcolor{secondgreen}#1}
\newcommand{\cmark}{\textcolor{gbzteal}{\ding{51}}}
\newcommand{\xmark}{\textcolor{gbzcoral}{\ding{55}}}
\newcommand{\pmark}{\textcolor{gbzamber}{\textbf{$\sim$}}}

\SetCommentSty{mycommfont}
\DontPrintSemicolon

\newcommand{\Wbase}{\mathcal{W}_{\mathrm{base}}}
\newcommand{\Winit}{\mathcal{W}_{0}}
\newcommand{\Oset}{\mathcal{O}}
\newcommand{\Env}{\mathcal{E}}

\newcommand{\mypara}[1]{\par\noindent\textbf{#1}\hspace{0.45em}}
\newcommand{\m}[1]{\ding{#1}} 

\renewcommand{\abscontent}{\noindent\parbox{\linewidth}{\absfont \theabstract}}
\titlespacing*{\section}{0pc}{1.9ex plus2pt minus1.5pt}{3pt}
\titlespacing*{\subsection}{0pc}{1.5ex plus1.5pt minus1pt}{2pt}
\title{Sci-Universe: Scaling Verifiable Scientific\\Environments via Trajectory Rewinding}
\author[1,2]{Yuxuan~Cai}
\author[1,2,*]{Jie~Zhou}
\author[1,2]{Yutao~Yang}
\author[1,2]{Zhilong~Ge}
\author[1]{Xinzhi~Wang}
\author[1,2]{Yuting~Shao}
\author[1]{Pei~Chu}
\author[1]{Tengyuan~Fan}
\author[1]{Han~Guo}
\author[1]{Xiaoyang~Wang}
\author[1]{Yangzhe~Peng}
\author[1]{Jiahui~Peng}
\author[1]{Zhifei~Ren}
\author[1]{Yuhong~Liu}
\author[1]{Jia~Yu}
\author[1]{Chao~Xu}
\author[1]{Guangyu~Wang}
\author[1,2]{Lin~Du}
\author[1,2]{Bihao~Zhan}
\author[2]{Bo~Mao}
\author[1,2]{Wenkai~Ji}
\author[2]{Qianjun~Pan}
\author[2]{Tianqi~Yu}
\author[1,2]{Jiakai~He}
\author[1]{Xin~Li}
\author[2]{Qin~Chen}
\author[1,2,$\dag$]{Wei~Li}
\author[1,$\dag$]{Jiantao~Qiu}
\author[3]{Zhenong~Jin}
\author[1]{Conghui~He}
\author[2]{Liang~He}
\affil[1]{Shanghai AI Laboratory}
\affil[2]{East China Normal University}
\affil[3]{Peking University}
\correspondingauthor{$^*$Corresponding author: Jie Zhou (\texttt{jzhou@cs.ecnu.edu.cn}), $^\dag$Project lead.}

\begin{document}
\sloppy

\begin{tcolorbox}[
  colback=AbstractBgColor,
  colframe=AbstractBgColor,
  arc=5pt,
  auto outer arc,
  boxrule=0pt,
  left=8pt,
  right=8pt,
  top=4pt,
  bottom=4pt,
  parbox=false,
  width=\textwidth,
  before skip=0pt,
  after skip=0pt,
  enlarge top by=-12pt
]
\begin{abstract}
Autonomous scientific agents need executable, deterministically verifiable environments pairing a researcher's specification, a pre-task workspace, and offline checks.
Unlike software engineering, where public pull requests provide issues, repositories, and tests, computational science relies on specialized empirical data and brittle toolchains that resist \emph{a priori} synthesis and rarely include tests.
Scalable pipelines fail under this gap: forward synthesis constructs fully synthetic sandboxes, whereas lossy trace reuse substitutes language world models or compromises offline isolation, verbatim intent, or uncapped verification.
We introduce \ourmethod, a three-stage framework for faithful trajectory rewinding from recorded research sessions:
(1)~8-discipline, 56-subdiscipline taxonomic sifting and precision-first grading to remove disciplinary skew and clerical noise;
(2)~dual-track rewinding separating user intent from verbatim pre-task restoration inside custom offline containers under a no-leak latch; and
(3)~reference-decoupled verification compiling deterministic checks from frozen requirements without discarding hard assertions missed by a reference solver.
\ourmethod shifts scientific environment scaling from fully synthetic construction toward faithfully rewinding real research.
\end{abstract}
\maketitle
\end{tcolorbox}

\begin{figure}[H]
    \centering
    \includegraphics[width=1.0\linewidth]{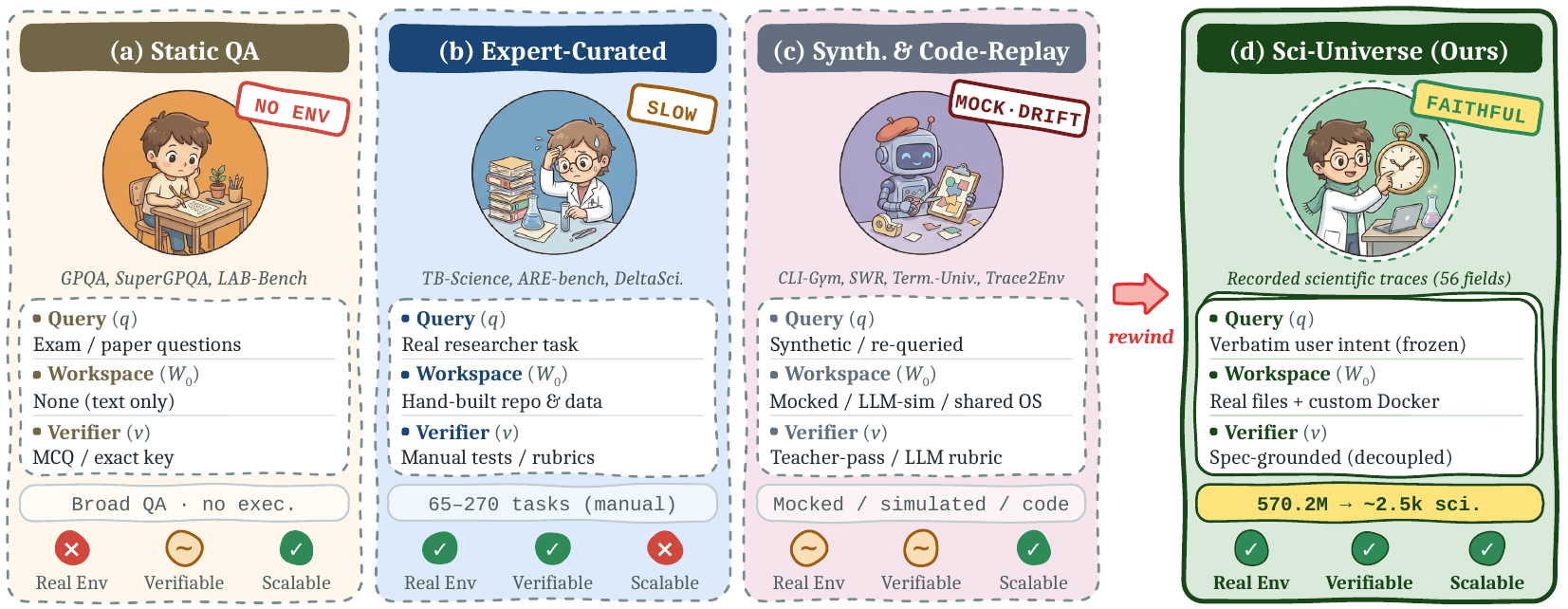}
    \caption{\textbf{Paradigms for constructing scientific agent environments.} (a)~Static QA omits workspaces; (b)~expert suites pair real workspaces with manual checks (65--270 tasks); (c)~synthetic gyms and lossy trace reuse build sandboxes from scratch or compromise offline isolation, verbatim intent, or uncapped grading; (d)~\ourmethod rewinds recorded trajectories into offline containers with frozen intent and reference-decoupled checks (\cmark~yes, \pmark~partial, \xmark~no; details in \Cref{tab:comparison}).}
    \label{fig:paradigm}
\end{figure}

\section{Introduction}
\label{sec:intro}

Progress in scientific agents is increasingly limited by execution environments rather than model reasoning alone.
Although language agents solve many textbook questions, they still struggle on authentic computational research, such as ScienceAgentBench~\citep{chen2025scienceagentbench}, SciCode~\citep{tian2024scicode}, Terminal-Bench~\citep{merrill2026terminalbench}, and SciWorkBench~\citep{zhang2026sciworkbench}.
Closing this gap via post-training and reinforcement learning~\citep{deepseek2025r1} requires executable environments uniting three parts: a faithful researcher specification, a runnable pre-task workspace with real data and domain software, and an offline deterministic verifier.
In software engineering, public pull requests and commit histories supply or seed all three parts at scale, powering SWE-bench~\citep{jimenez2024swebench}, SWE-Gym~\citep{pan2025swegym}, R2E-Gym~\citep{jain2025r2egym}, and SWE-rebench~\citep{badertdinov2025swerebench}.
Computational science has no comparable public stream: empirical datasets live in private directories atop version-brittle toolchains~\citep{wang2026researchenvbench}, task specifications evolve over multi-turn sessions, and everyday research rarely ships with unit tests.

Existing work falls into three families (\Cref{fig:paradigm}a--c), each trading away a core requirement.
\textbf{(I)~Static QA} benchmarks such as GPQA~\citep{rein2023gpqa}, SuperGPQA~\citep{du2025supergpqa}, and LAB-Bench~\citep{laurent2024labbench} test broad scientific knowledge without execution workspaces.
\textbf{(II)~Expert-curated execution suites} such as ScienceAgentBench~\citep{chen2025scienceagentbench}, SciCode~\citep{tian2024scicode}, CORE-Bench~\citep{siegel2024corebench}, Terminal-Bench-Science~\citep{tbenchscience2026}, and ARE-bench~\citep{lin2026arebench} deliver real workspace rigor, but manual authoring caps them at tens or hundreds of tasks.
\textbf{(III)~Scalable synthetic gyms and lossy trace-reuse pipelines} pursue scale via two routes: synthesizing or perturbing sandboxes, packaging skills, or masking public workflows (e.g., SWE-smith~\citep{yang2025swesmith}, CLI-Gym~\citep{lin2026cligym}, SkillGym~\citep{ge2026skillgym}, and SWR~\citep{li2026swr}); or reusing traces lossily, either via non-executable large language model (LLM) world models (Trace2Env~\citep{long2026trace2env} and SWE-World~\citep{sun2026sweworld}) or via shared online containers, re-queried prompts, and reference-capped or LLM-rubric grading (Terminal-Universe~\citep{wu2026terminaluniverse}, TerminalWorld~\citep{chu2026terminalworld}, and Trace2Eval~\citep{shi2026trace2eval}).

In computational science, both synthetic gyms and lossy trace-reuse pipelines break down because of a \textbf{scientific grounding asymmetry}: \emph{a priori} synthesis cannot reproduce real empirical artifacts and coupled domain constraints, whereas anchoring to a recorded session leaves only unobserved runtime gaps for bounded offline completion.
Real scientific inputs obey coupled physical invariants atop fragile domain software~\citep{wang2026researchenvbench}; deposited crystal structures with parenthesized uncertainties and borderline interatomic contacts (\Cref{app:case}), for example, are easily distorted under fully synthetic generation.
Empirical results confirm this gap: on ARE-bench~\citep{lin2026arebench}, strong agents drop from ${\sim}69\%$ (on general delivery criteria) to $28.4$--$40.0\%$ once genuine workspace-grounded constraints are verified.

Rewinding recorded research trajectories is therefore the natural path, yet turning uncurated traces into verifiable scientific environments confronts three coupled challenges that existing trace-reuse pipelines leave unresolved:
\m{182}~\textbf{Uncurated selection and length bias.} Real-world interaction logs mix broad disciplines with domain imbalance, repetition, and verbose clerical work, whereas existing replay pipelines either stay restricted to coding logs~\citep{chu2026terminalworld,shi2026trace2eval} or rely on coarse size heuristics~\citep{wu2026terminaluniverse} and length-biased screening that misallocate costly container builds (\Cref{sec:corpus_analysis}).
\m{183}~\textbf{Non-simulable stacks and intent drift.} Language world models struggle to predict high-entropy, execution-dependent tool observations~\citep{sun2026aewm}, shared containers break specialized offline stacks~\citep{wu2026terminaluniverse}, and inferring goals from agent actions or re-querying erodes tolerances and leaks solutions.
\m{184}~\textbf{Reference-capped or soft grading.} Single-teacher or single-oracle all-pass filters such as Terminal-Universe~\citep{wu2026terminaluniverse} and TerminalWorld~\citep{chu2026terminalworld} drop requirements beyond one reference solver's reach, whereas LLM rubrics such as Trace2Eval~\citep{shi2026trace2eval} cannot provide fast, deterministic, zero-LLM reinforcement-learning rewards.

\begin{insightbox}{Research Question}
\emph{How can we build complete, empirically grounded, deterministically verifiable scientific environments at scale directly from recorded trajectories, while anchoring workspaces in authentic artifacts, freezing verbatim intent, and keeping hard assertions beyond any single reference solver?}
\end{insightbox}

To answer this question, we introduce \ourmethod (\Cref{fig:framework}), a three-stage framework for \textbf{faithful scientific trajectory rewinding} (\Cref{sec:method}) built around three core design principles:
\m{182}~\textbf{Stage~I: Taxonomic sifting and precision-first grading (\Cref{sec:stage1}).} Because container forging is costly and raw logs are dominated by skewed IT traffic and verbose clerical work, Stage~I rebalances across scientific disciplines and selects for genuine domain expertise and reasoning depth rather than trace length.
\m{183}~\textbf{Stage~II: Dual-track isolated rewinding and bounded completion (\Cref{sec:stage2}).} To prevent post-task solution leakage and preserve irregular empirical inputs, Stage~II isolates verbatim intent extraction from pre-task file restoration, filling only unobserved runtime gaps inside custom offline containers.
\m{184}~\textbf{Stage~III: Reference-decoupled deterministic verification (\Cref{sec:stage3}).} Rather than letting a single reference solver cap task difficulty, Stage~III grounds deterministic verifiers directly in the frozen specification and separates test or environment defects from genuine solver shortfalls, repairing faults while keeping hard requirements scored.
In this way, \ourmethod transforms uncurated research sessions into self-contained, empirically grounded, and deterministically verifiable offline environments at scale, bridging the gap between manual scientific suites and automated environment construction.

\section{Related Work}
\label{sec:related}

\mypara{Scientific Benchmarks and Dry Labs.}
Scientific evaluation spans static QA, expert execution suites, and procedural dry labs.
Static QA benchmarks (GPQA~\citep{rein2023gpqa}, SuperGPQA~\citep{du2025supergpqa}, and biology-focused LAB-Bench~\citep{laurent2024labbench}) omit execution workspaces.
Expert-curated suites pair real code and data across scientific coding (SciCode~\citep{tian2024scicode}), paper- or data-backed discovery (ScienceAgentBench~\citep{chen2025scienceagentbench}, DiscoveryBench~\citep{majumder2024discoverybench}, CORE-Bench with 270 tasks~\citep{siegel2024corebench}, BixBench~\citep{mitchener2025bixbench}, and PaperBench~\citep{starace2025paperbench}), and realistic terminal or workspace tasks (Terminal-Bench~\citep{merrill2026terminalbench}, Terminal-Bench-Science~\citep{tbenchscience2026}, SciWorkBench~\citep{zhang2026sciworkbench}, DeltaScience with 65 private tasks~\citep{xu2026deltascience}, and ResearchEnvBench~\citep{wang2026researchenvbench}).
Procedural dry labs simulate fixed domain engines, including SciGym over 350 Systems Biology Markup Language (SBML) models~\citep{duan2025scigym} and Openhagen Worlds across 27 calibrated worlds~\citep{lorup2026openhagen}.
Unlike manual suites or narrow simulators, \ourmethod scales multi-discipline execution workspaces directly from recorded research traces.

\mypara{Repository Mining, Forward Synthesis, and Workflow Scaling.}
Scalable builders outside trace rewinding follow three strategies.
\textbf{Repository and PR mining} either harvests public PRs and unit tests (SWE-Gym~\citep{pan2025swegym}, SWE-rebench~\citep{badertdinov2025swerebench}, and SWE-Factory~\citep{guo2025swefactory}) or seeds commit- and codebase-level task and test synthesis (R2E-Gym~\citep{jain2025r2egym}, SWE-Flow~\citep{zhang2025sweflow}, SWE-Mirror~\citep{wang2025swemirror}, ProgramGen~\citep{xiong2026programgen}, and TerminalTraj~\citep{wu2026terminaltraj}).
\textbf{Forward synthesis, inversion, and evolution} build tasks without historical researcher data via bug injection or repository inversion (SWE-smith~\citep{yang2025swesmith} and CLI-Gym~\citep{lin2026cligym}), procedural or artifact-seeded authoring (Endless Terminals~\citep{gandhi2026endless}, TermiGen~\citep{zhu2026termigen}, CLI-Universe~\citep{hua2026cliuniverse}, SETA~\citep{shen2026seta}, Meta-Task~\citep{pan2026metatask}, and Cowork-Gym~\citep{zou2026coworkgym}), tool-sandbox synthesis (EnvScaler~\citep{song2026envscaler}, ScaleEnv~\citep{tu2026scaleenv}, Agent-World~\citep{dong2026agentworld}, and EnvFactory~\citep{xu2026envfactory}), and difficulty evolution (RST~\citep{li2026rst}, EnvEvol~\citep{fan2026envevol}, CalibForge~\citep{meng2026calibforge}, RTE~\citep{li2026rte}, TraceGym~\citep{song2026tracegym}, and TerminalHorizon~\citep{zou2026terminalhorizon}; also in SETA~\citep{shen2026seta}).
Skill-grounding frameworks turn reusable workflows into interactive tasks (SkillGym~\citep{ge2026skillgym}) or preserve source intent over synthesized containers (FACET~\citep{shi2026facet}), without rewinding empirical researcher datasets.
Closer to science, \textbf{scientific artifact mining} converts machine-learning (ML) papers into 281 tasks (RSI-Dojo~\citep{gao2026rsidojo}) or masks 500 public scientific workflows into 3,000 input/output (I/O) re-implementation tasks (SWR~\citep{li2026swr}).
Because these pipelines depend on clean codebases or synthetic schemas, they miss unversioned, empirically irregular research workspaces.

\mypara{Lossy Trace Reuse and Trace-to-World Simulation.}
Closest to \ourmethod are pipelines that turn recorded trajectories into interactive worlds or benchmarks, alongside reverse graphical user interface (GUI) task synthesis in OS-Genesis~\citep{sun2025osgenesis}.
\textbf{Non-executable trace-to-world simulation} replaces containers with neural simulators: Trace2Env~\citep{long2026trace2env} builds a worldbook queried by a language world model, while SWE-World~\citep{sun2026sweworld} and Qwen-AgentWorld~\citep{zuo2026qwenagentworld} train Docker-free simulators.
As AEWM~\citep{sun2026aewm} notes, however, language world models struggle on high-entropy, execution-dependent tool observations critical to numerical science.
\textbf{Executable trace replay} restores coding or GUI workspaces but compromises offline isolation, verbatim intent, or uncapped deterministic verification: TerminalWorld~\citep{chu2026terminalworld} mines 1,530 developer tasks from 80.9k terminal recordings under deterministic all-pass reference checks, SWE-Together~\citep{wu2026swetogether} recovers 109 git-backed sessions with an agentic judge and live LLM user simulator, Trace2World~\citep{wang2026trace2world} compiles 50 reconstructed GUI app environments, and Trace2Eval~\citep{shi2026trace2eval} restores 129 coding workspaces graded by LLM rubrics.
Scaling further, Terminal-Universe~\citep{wu2026terminaluniverse} replays public CLI and software-engineering (SWE) traces inside shared Ubuntu~24.04 containers with live network access, reaching 37.3k reconstructed environments and 32.0k verifier-filtered training trajectories through re-querying and single-teacher all-pass filtering.
In contrast, ARE-bench~\citep{lin2026arebench} manually curates 75 recruited researcher workspaces with human checklists without automation or deterministic tests.
\ourmethod instead unites broad scientific sifting, custom offline containers, frozen user intent, and reference-decoupled deterministic verification (\Cref{tab:comparison}).

\begin{table}[!t]
\centering
\caption{\textbf{Structural comparison across scientific benchmarks, synthetic gyms, and trace-reuse pipelines.} Evaluated across broad scientific scope, real pre-task files, offline containers, frozen intent, zero-LLM deterministic checks, reference-decoupled grading, and automated scaling (\cmark~yes, \pmark~partial, \xmark~no, ---~inapplicable). The comparison is structural rather than a ranking of empirical performance.}
\label{tab:comparison}
\scriptsize
\setlength{\tabcolsep}{0pt}
\renewcommand{\arraystretch}{1.02}
\begin{tabular*}{\textwidth}{@{\extracolsep{\fill}} ll *{7}{c} @{}}
\toprule
\textbf{System / Benchmark} & \textbf{Source} & \makecell{\textbf{Broad}\\\textbf{Sci.}} & \makecell{\textbf{Real}\\\textbf{Files}} & \makecell{\textbf{Offline}\\\textbf{Env.}} & \makecell{\textbf{Frozen}\\\textbf{Intent}} & \makecell{\textbf{Det.}\\\textbf{Verifier}} & \makecell{\textbf{Ref.-}\\\textbf{Decoupled}} & \textbf{Scalable} \\
\midrule
GPQA~\citep{rein2023gpqa} & Expert Exam & \cmark & \xmark & \xmark & --- & \cmark & --- & \xmark \\
LAB-Bench~\citep{laurent2024labbench} & Expert Bio. & \pmark & \xmark & \xmark & --- & \cmark & --- & \xmark \\
SciCode~\citep{tian2024scicode} & Expert / Paper & \cmark & \xmark & \xmark & \cmark & \cmark & \pmark & \xmark \\
CORE-Bench~\citep{siegel2024corebench} & Expert / Paper & \cmark & \cmark & \pmark & \cmark & \cmark & \pmark & \xmark \\
Terminal-Bench-Science~\citep{tbenchscience2026} & Expert / Paper & \cmark & \cmark & \pmark & \cmark & \cmark & \pmark & \xmark \\
SciWorkBench~\citep{zhang2026sciworkbench} & Expert / Lit. & \cmark & \cmark & \cmark & \cmark & \xmark & \cmark & \xmark \\
DeltaScience~\citep{xu2026deltascience} & Expert / Lit. & \cmark & \cmark & \cmark & \cmark & \pmark & \pmark & \xmark \\
\midrule
SWE-Gym~\citep{pan2025swegym} & GitHub PRs & \xmark & \cmark & \cmark & \cmark & \cmark & \pmark & \cmark \\
R2E-Gym~\citep{jain2025r2egym} & GitHub Commits & \xmark & \cmark & \cmark & \xmark & \cmark & \pmark & \cmark \\
SWE-rebench~\citep{badertdinov2025swerebench} & GitHub PRs & \xmark & \cmark & \cmark & \cmark & \cmark & \pmark & \cmark \\
CLI-Gym~\citep{lin2026cligym} & Repo Inversion & \pmark & \pmark & \cmark & \xmark & \cmark & \xmark & \cmark \\
TermiGen~\citep{zhu2026termigen} & Synthesis & \pmark & \xmark & \cmark & \xmark & \cmark & \xmark & \cmark \\
SETA~\citep{shen2026seta} & Notebooks / Evol. & \pmark & \pmark & \cmark & \xmark & \cmark & \xmark & \cmark \\
SkillGym~\citep{ge2026skillgym} & Skill Synthesis & \pmark & \xmark & \cmark & \xmark & \cmark & \xmark & \cmark \\
Cowork-Gym~\citep{zou2026coworkgym} & Work Synthesis & \pmark & \xmark & \cmark & \xmark & \pmark & \xmark & \cmark \\
FACET~\citep{shi2026facet} & Skill Synthesis & \pmark & \xmark & \cmark & \pmark & \cmark & \xmark & \cmark \\
CalibForge~\citep{meng2026calibforge} & Solver Evol. & \pmark & \xmark & \cmark & \xmark & \cmark & \xmark & \cmark \\
SWR~\citep{li2026swr} & Sci.\ Workflows & \pmark & \cmark & \pmark & \xmark & \cmark & \xmark & \cmark \\
RSI-Dojo~\citep{gao2026rsidojo} & ML Papers & \pmark & \pmark & \pmark & \xmark & \pmark & \xmark & \pmark \\
\midrule
Trace2Env~\citep{long2026trace2env} & World Model & \pmark & \xmark & \xmark & \pmark & \xmark & --- & \cmark \\
SWE-World~\citep{sun2026sweworld} & World Model & \xmark & \xmark & \xmark & \pmark & \xmark & --- & \cmark \\
ARE-bench~\citep{lin2026arebench} & Recruited Sci. & \cmark & \cmark & \pmark & \cmark & \xmark & \cmark & \xmark \\
TerminalWorld~\citep{chu2026terminalworld} & CLI Logs & \xmark & \pmark & \cmark & \pmark & \cmark & \xmark & \cmark \\
SWE-Together~\citep{wu2026swetogether} & Code Sessions & \xmark & \cmark & \xmark & \pmark & \xmark & \cmark & \pmark \\
Trace2Eval~\citep{shi2026trace2eval} & Code Traces & \xmark & \cmark & \pmark & \cmark & \xmark & \cmark & \pmark \\
Terminal-Universe~\citep{wu2026terminaluniverse} & Code / CLI Logs & \xmark & \pmark & \xmark & \pmark & \cmark & \xmark & \cmark \\
\midrule
\rowcolor{ourrow}
\textbf{\ourmethod (Ours)} & Sci.\ Traces & \cmark & \cmark & \cmark & \cmark & \cmark & \cmark & \cmark \\
\bottomrule
\end{tabular*}
\end{table}

\section{Method}
\label{sec:method}

\begin{figure}[!t]
    \centering
    \includegraphics[width=1.0\textwidth]{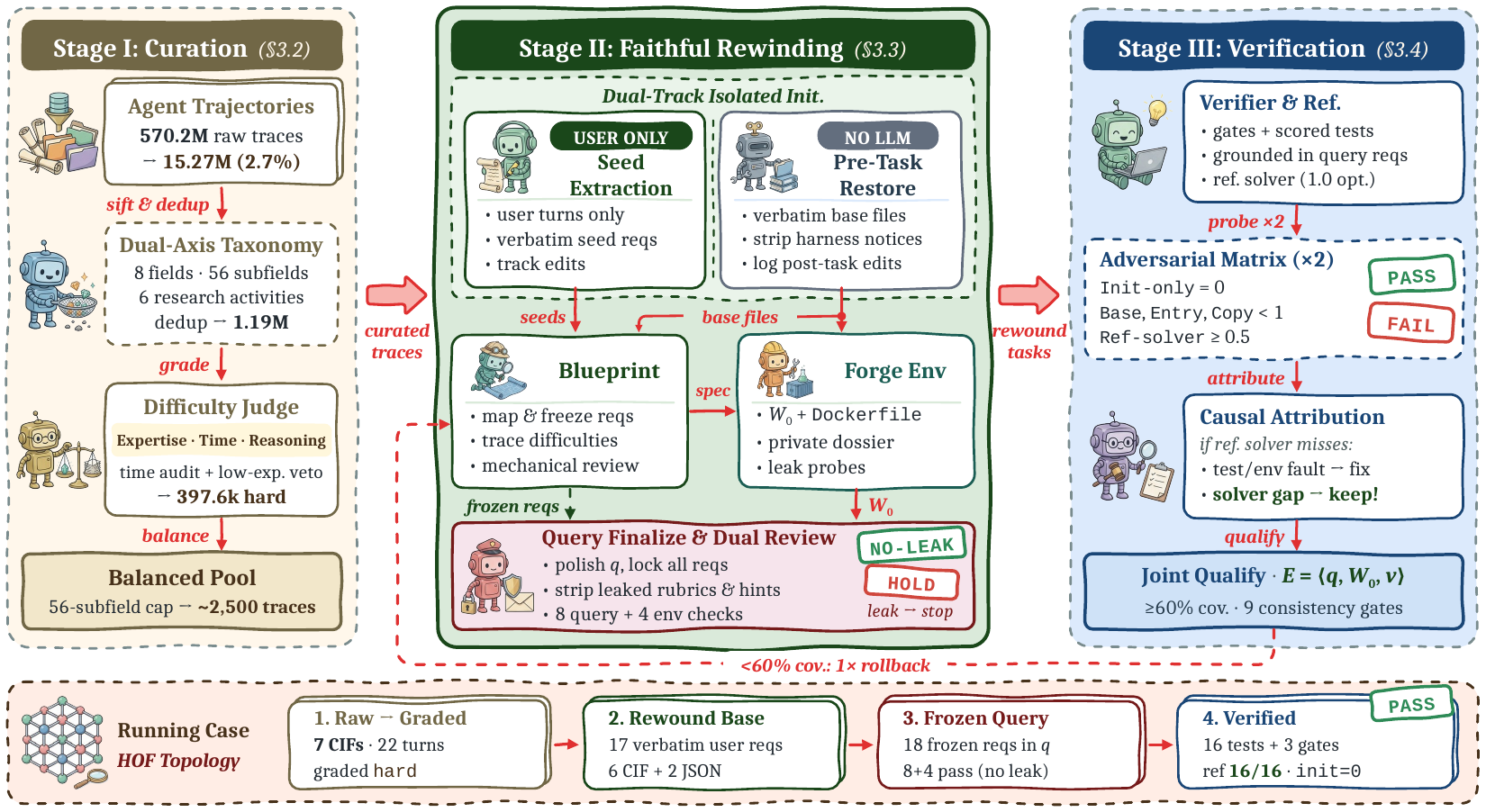}
    \caption{\textbf{Overview of \ourmethod.} (Top)~Stages~I--III convert raw trajectories into offline environments $\Env = \langle q, \Winit, v \rangle$ via taxonomic precision-first sifting, dual-track isolated rewinding, and reference-decoupled verification (\code{1.0 opt.}: no all-pass reference requirement). (Bottom)~Crystallography walkthrough (22 turns; \Cref{app:case}) exporting 16 scored assertions and 3 gates under \code{partial\_coverage}.}
    \label{fig:framework}
\end{figure}

\ourmethod (\Cref{fig:framework}) turns uncurated scientific trajectories into self-contained, deterministically verifiable offline environments.
We unify environment constructors under one formalism ($\triangleright$~\Cref{sec:formulation}), then implement its four operators across Stage~I sifting and grading ($\triangleright$~\Cref{sec:stage1}), Stage~II dual-track rewinding and offline container forging ($\triangleright$~\Cref{sec:stage2}), and Stage~III reference-decoupled verification ($\triangleright$~\Cref{sec:stage3}).
Complete pseudocode for Stages~II--III appears in \Cref{alg:scirewind} (\Cref{app:verification}).

\subsection{Problem Formulation}
\label{sec:formulation}

We represent a scientific environment as a triple $\Env = \langle q, \Winit, v \rangle \in \mathcal{Q} \times \mathcal{W} \times \mathcal{V}$, pairing a standalone text query $q \in \mathcal{Q}$, an executable offline pre-task workspace state $\Winit \in \mathcal{W}$ (pinned image plus filesystem state), and a deterministic verifier $v \in \mathcal{V} \subseteq [0,1]^{\mathcal{W}}$ over post-rollout workspaces.
Let $\tau = (\tau_u, \tau_{\mathrm{exec}}) \in \mathcal{T}$ denote a recorded agent trajectory separating user turns $\tau_u$ from all non-user events $\tau_{\mathrm{exec}}$ (assistant prose, tool calls, and tool outputs).
Environment constructors can be expressed via a selector $\Phi: \mathcal{T} \to \{0,1\}$ (or over general source artifacts $\mathcal{I}$) and three operators $(f_q, f_w, f_v)$, allowing abstention $\bot \in \{\code{unverified}, \code{failed}, \code{held\_red\_line}\}$ when quality or safety gates fail:
\begin{equation}
\label{eq:ctor}
\Env = \big\langle q,\; \Winit,\; v \big\rangle = \big\langle f_q(\mathcal{I}),\; f_w(\mathcal{I}),\; f_v(q, \Winit, s_{\mathrm{ref}}) \big\rangle \in (\mathcal{Q}\times\mathcal{W}\times\mathcal{V}) \cup \{\bot\}, \qquad \text{s.t. } \Phi(\mathcal{I}) = 1,
\end{equation}
where $s_{\mathrm{ref}}$ is an optional reference solution used during verifier validation.
In \ourmethod ($\mathcal{I} = \tau$), $(f_q, f_w)$ form a coupled Stage~II pipeline mediated by $(\Oset, \Wbase, \mathcal{B}, \mathcal{D}_{\mathrm{priv}})$ (with one optional Stage~III coverage rollback), and $s_{\mathrm{ref}}$ is generated internally from $(q, \Winit, \mathcal{D}_{\mathrm{priv}})$ rather than supplied externally (\Cref{alg:scirewind}).

Existing paradigms correspond to restricted cases of \Cref{eq:ctor}: static QA omits execution ($f_w = \emptyset$); repository and workflow mining (SWE-Gym~\citep{pan2025swegym}, R2E-Gym~\citep{jain2025r2egym}, and SWR~\citep{li2026swr}) restrict $\mathcal{I}$ to PRs, commit histories, or clean workflows with existing oracles or tests; forward synthesis, inversion, skill grounding, and evolution (SWE-smith~\citep{yang2025swesmith}, CLI-Gym~\citep{lin2026cligym}, Cowork-Gym~\citep{zou2026coworkgym}, FACET~\citep{shi2026facet}, and RST~\citep{li2026rst}) synthesize or perturb $f_w$ \emph{a priori}; trace-to-world simulators (Trace2Env~\citep{long2026trace2env}, Qwen-AgentWorld~\citep{zuo2026qwenagentworld}, and SWE-World~\citep{sun2026sweworld}) replace $f_w$ with a language world model; and executable trace replay compromises offline isolation, verbatim intent, or uncapped deterministic checks (Terminal-Universe~\citep{wu2026terminaluniverse} uses shared networked Ubuntu~24.04 containers, re-queried prompts, and single-teacher all-pass checks; TerminalWorld~\citep{chu2026terminalworld} uses single-oracle all-pass checks; Trace2Eval~\citep{shi2026trace2eval} uses an LLM-rubric judge).

Guided by the scientific grounding asymmetry (\Cref{sec:intro}), \ourmethod instead enforces three \textbf{faithful scientific rewinding} invariants on every exported $\Env$:
\m{182}~\textbf{intent fidelity}, tracing every requirement in $q$ verbatim to $\tau_u$ ($\mathrm{prov}(q) \subseteq \tau_u$) while blocking re-querying drift and $\tau_{\mathrm{exec}}$ leakage;
\m{183}~\textbf{evidence-anchored pre-task isolation}, keeping observed pre-task files verbatim inside $\Winit$ ($\Winit[\phi] = \Wbase[\phi]$ for $\phi \in \mathrm{Files}(\Wbase)$) with $\mathrm{Files}(\Winit) \cap \mathcal{M}_{\mathrm{post}} = \emptyset$ in a custom offline container, filling only unobserved runtime gaps via bounded completion; and
\m{184}~\textbf{spec-grounded, reference-decoupled verification}, grading strictly against frozen requirements in $(q, \mathcal{B})$ while admitting $v(\mathcal{W}(s_{\mathrm{ref}})) \in [\alpha_{\mathrm{ref}}, 1]$ rather than requiring $1.0$.

\subsection{Stage I: Taxonomic Sifting and Precision-First Difficulty Grading}
\label{sec:stage1}

Stage~I implements the selector $\Phi(\tau)$ in \Cref{eq:ctor} to isolate high-precision scientific trajectories before costly offline container forging.

\mypara{Taxonomic Sifting and Deduplication.}
Simple size heuristics (e.g., $\ge 5$ files and $\ge 100$ lines in Terminal-Universe~\citep{wu2026terminaluniverse}) are overwhelmed by cybersecurity sessions and repeated runs (\Cref{sec:corpus_analysis}).
\ourmethod applies a three-step pre-grading cascade:
\m{182}~a \textbf{long-horizon filter} ($\ge 50\text{k}$ tokens, $\ge 20$ tool calls, and $\ge 20$ interaction rounds, i.e., total turns/steps distinct from user turns $|\tau_u|$) drops brief Q\&A exchanges, trading recall on concise tasks for precision on multi-step tool-intensive research;
\m{183}~\textbf{dual-axis taxonomic tagging} classifies traces across 8 disciplines, 56 subdisciplines, and 6 core research activities (literature review, discovery, method design, implementation, result analysis, and synthesis; \Cref{app:taxonomy}); and
\m{184}~\textbf{two-level deterministic deduplication} collapses repeated sessions and identical user requests, invariant to masked variable tokens.
Our core pipeline targets CPU-Linux tasks; auxiliary hygiene tags and an offline tool-mocking extension appear in \Cref{app:grading,app:mock}.

\mypara{Precision-First Difficulty Grading.}
Even after deduplication, trace length and uncalibrated judges conflate clerical volume (bulk reading, drafting, and rework) with genuine scientific difficulty.
Because forging a custom container costs far more than discarding a borderline trace, Stage~I uses a single-pass, precision-first difficulty grader.
After filtering structural artifacts (framework callbacks, continuation stubs, and blueprint-embedded prompts; \Cref{app:grading}), a selective time audit strips clerical effort and scores each trace $\tau$ on three ordinal axes: domain expertise depth $d_E(\tau) \in \{0,\dots,3\}$, effective core effort time $d_T(\tau) \in \{0,\dots,4\}$ (upper tiers $\ge 4\text{ h}$), and reasoning depth $d_R(\tau) \in \{0,\dots,3\}$.
Let $\mathcal{U}(\tau)$ be the attributed difficulty sources, split into genuine sources $\mathcal{U}_{\mathrm{sub}}$ and veto-only causes $\mathcal{U}_{\mathrm{veto}}$ (volume, formatting, or rework), and let $a(\tau) \in \{0,1\}$ flag an abandoned core query.
To prevent lengthy clerical traces from compensating for low specialization via linear summation, we compute a veto-gated difficulty score:
\begin{equation}
\begin{aligned}
S(\tau) &= \Gamma(\tau)\,\bigl(w_E\,d_E(\tau) + w_T\,d_T(\tau) + w_R\,d_R(\tau)\bigr), \qquad w_E > w_T > w_R > 0, \\
\Gamma(\tau) &= \mathbf{1}\big[d_E(\tau) \ge \delta_E\big] \cdot \mathbf{1}\big[\mathcal{U}(\tau) \cap \mathcal{U}_{\mathrm{sub}} \neq \emptyset\big] \cdot \bigl(1 - a(\tau)\bigr),
\end{aligned}
\label{eq:diff_score}
\end{equation}
where $(w_E, w_T, w_R) = (3.0, 2.0, 1.5)$ prioritize domain expertise, $\delta_E = 2$ is the specialist floor, and $\Gamma(\tau) \in \{0,1\}$ is the precision-first gate.
When $\Gamma(\tau) = 0$, $S(\tau)$ zeroes and the trace is rejected regardless of length.
For admissible traces ($\Gamma(\tau) = 1$), binary and audit routing follows explicit axis floors $(\delta_E, \delta_T, \delta_R) = (2, 3, 2)$ and deterministic sequential rules, while $S(\tau)$ (lower-corner reference scores $\theta_{\mathrm{bdr}} = 15.0, \theta_{\mathrm{top}} = 18.0$; \Cref{tab:grading_hparams}) provides rubric calibration and within-band priority ordering.
Borderline specialist traces ($d_E = \delta_E, d_T \ge \delta_T, d_R \ge \delta_R$) must clear a three-question anti-false-positive audit, whereas frontier traces ($d_E = 3, d_T \ge \delta_T$) qualify directly, enforced by deterministic rule checks (\Cref{app:grading}).

\mypara{Taxonomic Rebalancing and Portfolio Selection.}
From the 397.6k \code{hard}-graded pool (\Cref{sec:corpus_analysis}), a four-step cascade narrows candidates to ${\sim}2{,}500$ balanced scientific traces ($\Phi(\tau) = 1$) for Stage~II: hygiene filtering (excluding GPU training, credentials, external-only calls, and canaries), project-level clustering to remove near-duplicate workflows, per-subdiscipline balancing caps across all 56 categories, and AI-assisted feasibility curation.

\subsection{Stage II: Faithful Rewinding and Offline Container Forging}
\label{sec:stage2}

Given selected traces ($\Phi(\tau) = 1$), Stage~II implements $(f_q, f_w)$ in \Cref{eq:ctor} to recover the standalone query $q$ and offline pre-task workspace $\Winit$ without leaking post-task work or altering observed files.

\mypara{Dual-Track Isolated Initialization.}
Feeding a full trajectory to one LLM leaks post-task answers into $q$ and silently rewrites irregular inputs.
\ourmethod splits initialization into two strictly isolated tracks.
\textbf{Track~A (user-only seed extraction)} reads only user turns $\tau_u$, with zero access to assistant prose or tool outputs, extracting an itemized seed-requirement set $\Oset$ anchored to verbatim quotes while resolving mid-session edits and retractions.
Consequently, subtle follow-up references relying solely on assistant replies must either ground against $\Wbase$ during blueprint drafting or fail standalone clarity review rather than peeking at $\tau_{\mathrm{exec}}$.
\textbf{Track~B (deterministic pre-task restoration)} runs a rule-based parser over pre-edit read and listing observations in $\tau_{\mathrm{exec}}$, strips appended harness notices, writes observed pre-task files verbatim into $\Wbase$, and logs assistant write or modify paths in $\mathcal{M}_{\mathrm{post}}$ for leak scanning.

\mypara{Grounded Blueprint and Bounded Offline Forging.}
A sandboxed blueprint agent maps active items of $\Oset$ against $\Wbase$ into a frozen blueprint $\mathcal{B}$ under a strict zero-drop, zero-invention rule (allowing atomic splitting of compound items); ungrounded additions or dropped items fail automatic checks, and every difficulty point must come from the trace.
Because real research workspaces often omit full runtime specifications or binary dependencies~\citep{wang2026researchenvbench}, our forging agent performs \textbf{bounded completion} under a strict preference hierarchy: verbatim $\Wbase$ $\succ$ pinned public packages, repositories, and datasets $\succ$ minimal schema-matched leak-free fixtures.
Starting from untouched $\Wbase$, it builds a custom offline \code{Dockerfile} pinned to exact domain libraries (avoiding shared-Ubuntu limits~\citep{wu2026terminaluniverse}) and restores unobserved project trees or runtime assets, explaining why forged containers span hundreds of files and tens of megabytes from ${\sim}160\text{k}$-token traces while keeping observed empirical data verbatim (\Cref{sec:env_stats}).
Read-only/pinned fetching occurs strictly at Stage~II build time; all rollouts and Stage~III probes execute offline.
Hidden solver context is isolated in a private verification dossier $\mathcal{D}_{\mathrm{priv}}$ (stripped before export), and post-build probes scan $\Winit$ against $\mathcal{M}_{\mathrm{post}}$ for answer leakage.

\mypara{Frozen Query Finalization and No-Leak Latch.}
Query finalization enforces bijective 1:1 preservation of every frozen requirement in $\mathcal{B}$ inside $q$, keeping all researcher constraints while excluding mid-session debugging hints or polisher cues, followed by independent dual review (8 query checks and 4 environment checks; \Cref{app:verification}).
A \textbf{no-leak latch} prevents later edits from downgrading a clean revision's \code{no\_leak} status; if a draft leaks, at most one targeted de-leak pass runs before halting as \code{held\_red\_line}.
While this latch blocks literal answer and rubric leakage, pinning domain libraries in a custom \code{Dockerfile} brings an inherent trade-off between offline reproducibility and subtle tool-choice cues.

\subsection{Stage III: Reference-Decoupled Verification and Qualification}
\label{sec:stage3}

With $(q, \Winit)$ locked alongside $\mathcal{B}$ and $\mathcal{D}_{\mathrm{priv}}$, Stage~III implements $f_v(q, \Winit, s_{\mathrm{ref}})$ in \Cref{eq:ctor} to compile and certify an offline deterministic verifier $v$.

\mypara{Layered, Spec-Grounded Verifier.}
To provide fast, deterministic, zero-LLM reward signals without letting tampered fixtures earn partial credit, Stage~III compiles a deterministic Python test suite grounded strictly in $(q, \mathcal{B})$ over $\Winit$:
\begin{equation}
\label{eq:score}
v(\mathcal{W}) = \mathbf{1}\left[\prod_{g \in \mathcal{G}_{\mathrm{pre}} \cup \mathcal{G}_{\mathrm{del}}} g(\mathcal{W}) = 1\right] \cdot \frac{1}{|\mathcal{C}|} \sum_{c \in \mathcal{C}} c(\mathcal{W}),
\end{equation}
where $g, c: \mathcal{W} \to \{0,1\}$ are binary checks with $|\mathcal{C}| \ge 1$, $\mathcal{G}_{\mathrm{pre}}$ check fixture integrity, $\mathcal{G}_{\mathrm{del}}$ check output presence and coarse format/schema, and $\mathcal{C}$ are equal-weight scored assertions tied to frozen requirements and difficulty points.
Failing any verifier gate zeroes $v(\mathcal{W})$, while uniform weights avoid subjective cross-discipline weighting (with gates and shallow-proxy review guarding trivial partial credit, though assertion-granularity skew remains a known trade-off; \Cref{app:case}).

\begin{figure}[!t]
    \centering
    \includegraphics[width=1.0\textwidth]{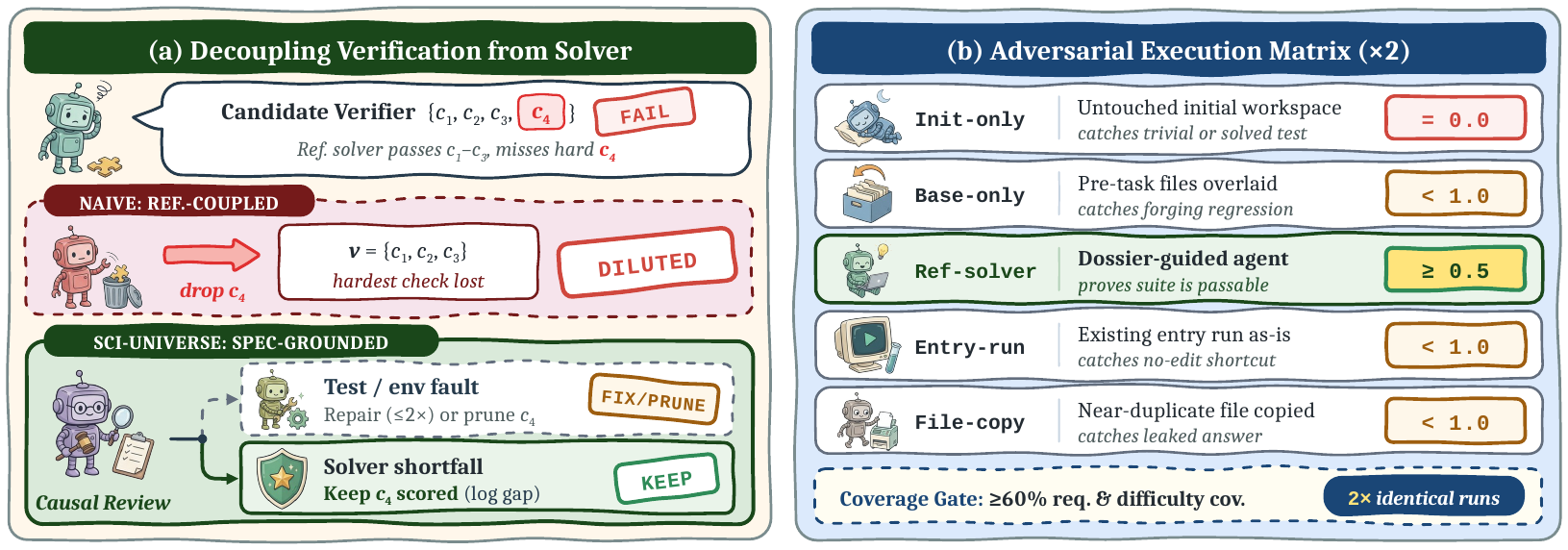}
    \caption{\textbf{Reference-decoupled verification and adversarial probe matrix.} (a)~Unlike reference-coupled filters that drop missed hard checks ($c_4$), \ourmethod repairs or prunes only test/environment faults and keeps solver shortfalls scored alongside one bounded solver rework. (b)~Candidate verifiers execute twice offline across applicable probes, enforcing determinism, $\ge 60\%$ coverage, and \code{Ref-solver} $\ge 0.5$.}
    \label{fig:verifier}
\end{figure}

\mypara{Adversarial Probe Matrix and Causal Attribution.}
Automated grading faces two opposite risks: unsolved tasks can mask broken or bypassable graders~\citep{luecheelip2026hardness}, yet single-teacher or single-oracle all-pass filters (Terminal-Universe~\citep{wu2026terminaluniverse}, TerminalWorld~\citep{chu2026terminalworld}, and RST~\citep{li2026rst}) delete demanding scientific requirements.
\ourmethod uses an internally generated, dossier-guided reference solution $s_{\mathrm{ref}}$ strictly to probe non-vacuity ($\ge \alpha_{\mathrm{ref}} = 0.5$, all gates passing) rather than requiring $1.0$.
Each candidate verifier executes twice offline, certifying execution determinism on fixed workspaces (distinct from solver stochasticity, handled via numeric tolerances), across up to five probes (\Cref{fig:verifier}b, \Cref{app:verification}): \code{Init-only} ($= 0.0$), \code{Base-only} ($< 1.0$, overlaying raw $\Wbase$ onto $\Winit$ to detect forging regressions or pre-existing work), \code{Ref-solver} ($\ge 0.5$), and conditionally applicable shortcut probes \code{Entry-run} ($< 1.0$) and \code{File-copy} ($< 1.0$).
Within bounded repair rounds (at most two test repairs and one solver rework), causal attribution prunes trivial \code{Init-only}-passing or brittle checks and separates \code{Ref-solver} misses (\Cref{fig:verifier}a) into \m{182}~\textbf{test/environment faults} (repaired, or pruned only if unresolved) versus \m{183}~\textbf{solver shortfalls} (or ambiguous causes), which stay scored in $\mathcal{C}$ with unpassed assertions recorded in bundle metadata (relying on static review rather than an execution witness for ambiguous misses).

\mypara{Coverage Floor and Release Qualification.}
Direct requirement coverage $\mathrm{cov}_{\mathrm{req}}(v) = |\mathcal{R}_{\mathrm{cov}}(v)| / |\mathcal{R}(\mathcal{B})|$ and difficulty-point coverage $\mathrm{cov}_{\mathrm{diff}}(v) = |\mathcal{D}_{\mathrm{cov}}(v)| / |\mathcal{D}(\mathcal{B})|$ must each reach $\gamma = 60\%$; falling short on generation~1 triggers one rollback to blueprint drafting ($\mathcal{B}$).
Hard execution or probe failures halt as \code{failed}.
Otherwise, nine release conditions verify cross-artifact consistency across $\Wbase$, $\Winit$, $q$, and $v$, routing each bundle into exportable or blocked tiers (\Cref{app:verification}).

\section{Dataset Analysis, Environment Statistics, and Case Study}
\label{sec:analysis}

We validate \ourmethod across three analyses: a Stage~I audit over 570.2M trajectories with difficulty-grader validation ($\triangleright$~\Cref{sec:corpus_analysis}), distributional profiles of constructed \code{hard}-graded environments and offline rollouts ($\triangleright$~\Cref{sec:env_stats}), and an end-to-end multi-turn computational virology case study ($\triangleright$~\Cref{sec:case_study}).

\subsection{Corpus Curation Audit and Difficulty Grader Validation}
\label{sec:corpus_analysis}

\begin{figure}[!t]
    \centering
    \includegraphics[width=1.0\textwidth]{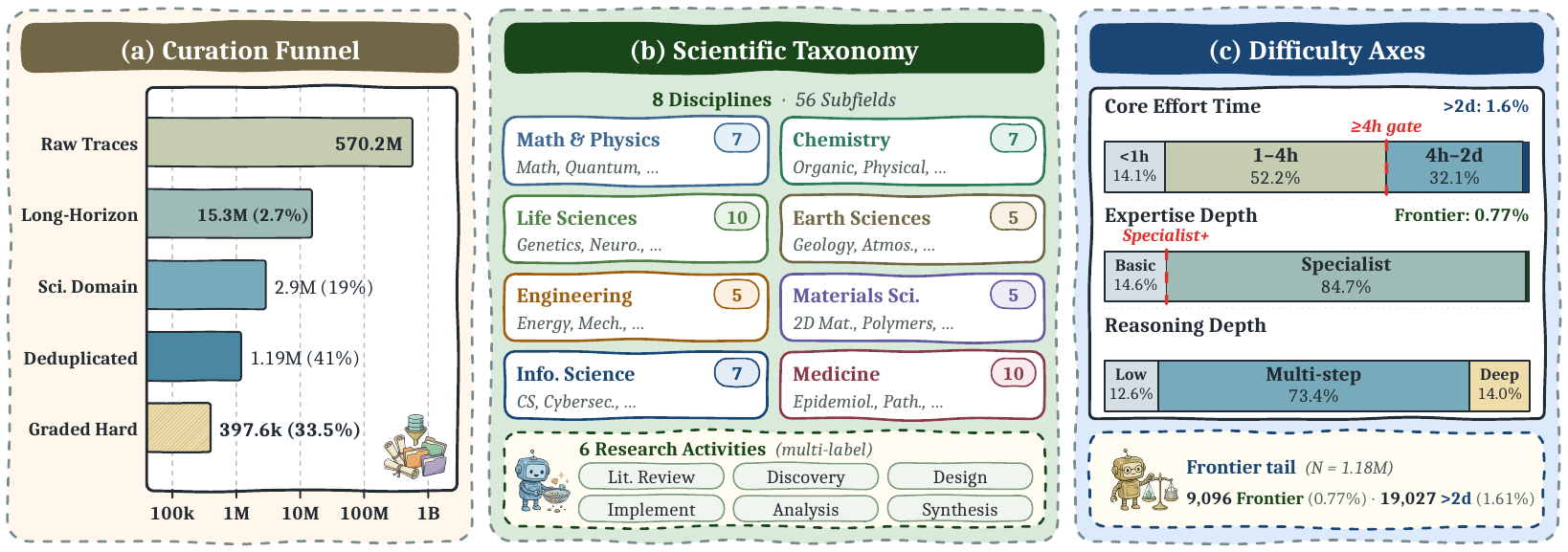}
    \caption{\textbf{Stage~I curation funnel, taxonomy, and difficulty distributions across 570.2M trajectories.} (a)~Funnel to 397.6k \code{hard} traces (33.5\% of 1,185,610 validly graded after 2,840 skips; \Cref{tab:funnel}). (b)~8~disciplines (56~subdisciplines) and 6~activities (\Cref{tab:l1_breakdown,tab:activities}). (c)~Difficulty axes over $N=1.18\text{M}$ ($1{,}180{,}941$) binary-labeled traces (dashed lines: 4~h and specialist cutoffs).}
    \label{fig:corpus}
\end{figure}

\mypara{Raw Trajectories Overwhelm Non-Information Science by 17.5$\times$.}
As shown in \Cref{fig:corpus}a--b (\Cref{tab:funnel,tab:l1_breakdown}), Stage~I sifts 570.2M normalized traces down to 397.6k \code{hard} scientific traces (33.54\% of 1.19M validly graded), yet Information Science absorbs 94.54\% of multi-label \code{hard} hits (85.37\% cybersecurity alone) versus 5.41\% across all seven non-information sciences combined, leaving 22 of 56 subdisciplines below 100 hits (\Cref{tab:scarce}).
Without taxonomic balancing, generic file-count heuristics~\citep{wu2026terminaluniverse} therefore flood downstream forging with cybersecurity while starving rare scientific fields.

\mypara{Over Half of Scientific Traces Cluster Below 4 Hours.}
Even after taxonomic filtering, 52.18\% of the 1,180,941 binary-labeled traces (\Cref{fig:corpus}c; excluding 4,669 \code{undeterminable}) sit in the 1--4~h band below the four-hour cutoff, while only 1.61\% exceed two workdays and 0.77\% reach frontier expertise.
In our boundary audit, 37 of 38 human-reviewed three-model disagreements sat on this four-hour boundary and came from routine reading and report or workbook drafting (\Cref{app:grading}).

\begin{table}[!t]
\centering
\caption{\textbf{Precision-first difficulty grader validation on the 100-trace audit (40 dev + 60 holdout).} Evaluated against frontier-model gold labels ($n_{\mathrm{hard}} = 11$ \code{hard}, 88 \code{not\_hard}, 1 \code{undeterminable}); single-pass variants run on DeepSeek-V4.1-Flash-1017 (mean latency in parentheses).}
\label{tab:grader}
\begin{adjustbox}{max width=\textwidth}
\small
\begin{tabular}{lcccccccc}
\toprule
\textbf{Grader Variant (Avg.\ Time)} & \textbf{Acc.} & \textbf{$\kappa$} & \textbf{FP / FN} & \textbf{Prec.} & \textbf{$F_{0.5}$} & \textbf{Asym.\ ($\downarrow$)} & \textbf{Holdout (/60)} & \textbf{Human (/59)} \\
\midrule
Agentic Sage-S2.1-Flash (269.8~s) & 68 & 0.266 & 31 / 1 & 0.244 & 0.286 & 95 & --- & 37 (21 FP) \\
Agentic DeepSeek-V4.1-Flash-1017 (239.9~s) & 83 & 0.362 & 12 / 4 & 0.368 & 0.402 & 41 & --- & \bestcell{52 (3 FP)} \\
\midrule
Prior single-pass rubric (46.5~s) & 95 & 0.802 & 5 / 0 & 0.688 & 0.733 & 15 & 57 (3 FP) & 50 (3 FP) \\
Weighted 3-axis score only (31.0~s) & 94 & 0.671 & 1 / 5 & \secondcell{0.857} & 0.769 & 8 & \secondcell{58 (0 FP)} & 50 (0 FP) \\
Selective time audit only (28.6~s) & \secondcell{97} & \secondcell{0.842} & 0 / 3 & \bestcell{1.000} & \secondcell{0.930} & \secondcell{3} & \bestcell{59 (0 FP)} & \secondcell{51 (0 FP)} \\
\rowcolor{ourrow}
\textbf{\ourmethod Full (30.4~s)} & \bestcell{98} & \bestcell{0.899} & 0 / 2 & \bestcell{1.000} & \bestcell{0.957} & \bestcell{2} & \bestcell{59 (0 FP)} & \secondcell{51 (0 FP)} \\
\bottomrule
\end{tabular}
\end{adjustbox}
\vspace{2pt}
\parbox{\textwidth}{\scriptsize\raggedright
\textbf{Notes:} \colorbox{bestgreen}{\textbf{Best}} and \colorbox{secondgreen}{second-best} shaded; ``---'' marks baselines without a separate holdout split. $\mathrm{Asym.} = 3\mathrm{FP} + \mathrm{FN} + \mathrm{miss\_und}$ (\Cref{app:grading}); ``Human (/59)'' reports non-tie human agreement (frontier-model labeler: 51/59, 1~FP).}
\end{table}

\mypara{Precision-First Grading Suppresses False Positives.}
Multi-step agentic baselines (\Cref{tab:grader}) severely over-predict difficulty by rewarding clerical length, emitting 12--31 false positives per 100 traces at 239.9--269.8~s/trace.
In our ablation ladder, a prior single-pass rubric runs in 46.5~s but leaks 5~FP (Asym.\ $= 15$); weighted three-axis scoring trims FP to 1 at lower recall (5~FN, $\kappa = 0.671$), while the selective time audit alone reaches 0/89~FP (97/100, $\kappa = 0.842$, Asym.\ $= 3$, 59/60 holdout).
Combining both in \ourmethod Full yields 59/60 (0~FP) held out and 98/100 overall ($\kappa = 0.899$, 0/89~FP, recall $9/11 = 81.8\%$, $F_{0.5} = 0.957$, Asym.\ $= 2$) in 30.4~s/trace, $7.9\times$ faster than its agentic counterpart on the same backbone.
\ourmethod Full and the selective time audit tie on both the 60-trace holdout (59/60, 0~FP) and 59 non-tie human labels (51/59, 0~FP), differing by one item on the 40-trace calibration set (39/40 vs.\ 38/40) and confirming clerical-volume auditing as the primary driver.
On human labels, Agentic DeepSeek-V4.1-Flash-1017 gains one raw match (52/59) at 3~FP, whereas \ourmethod Full matches the frontier-model labeler (51/59) with 0~FP; finite-sample bounds remain non-trivial at $n_{\mathrm{hard}} = 11$, yet stripping clerical volume reliably suppresses false positives before forging.

\begin{insightbox}{Takeaway}
Raw corpora combine a $17.5\times$ skew against non-information sciences with 52.18\% sub-4~h clerical clustering where agentic judges emit 12--31~FP/100. Pairing 56-subdiscipline balancing with single-pass clerical time auditing reaches 0/89~FP (59/60 held out) at $7.9\times$ lower latency.
\end{insightbox}

\subsection{Constructed Environment and Rollout Characteristics}
\label{sec:env_stats}

\begin{figure}[!t]
    \centering
    \includegraphics[width=1.0\textwidth]{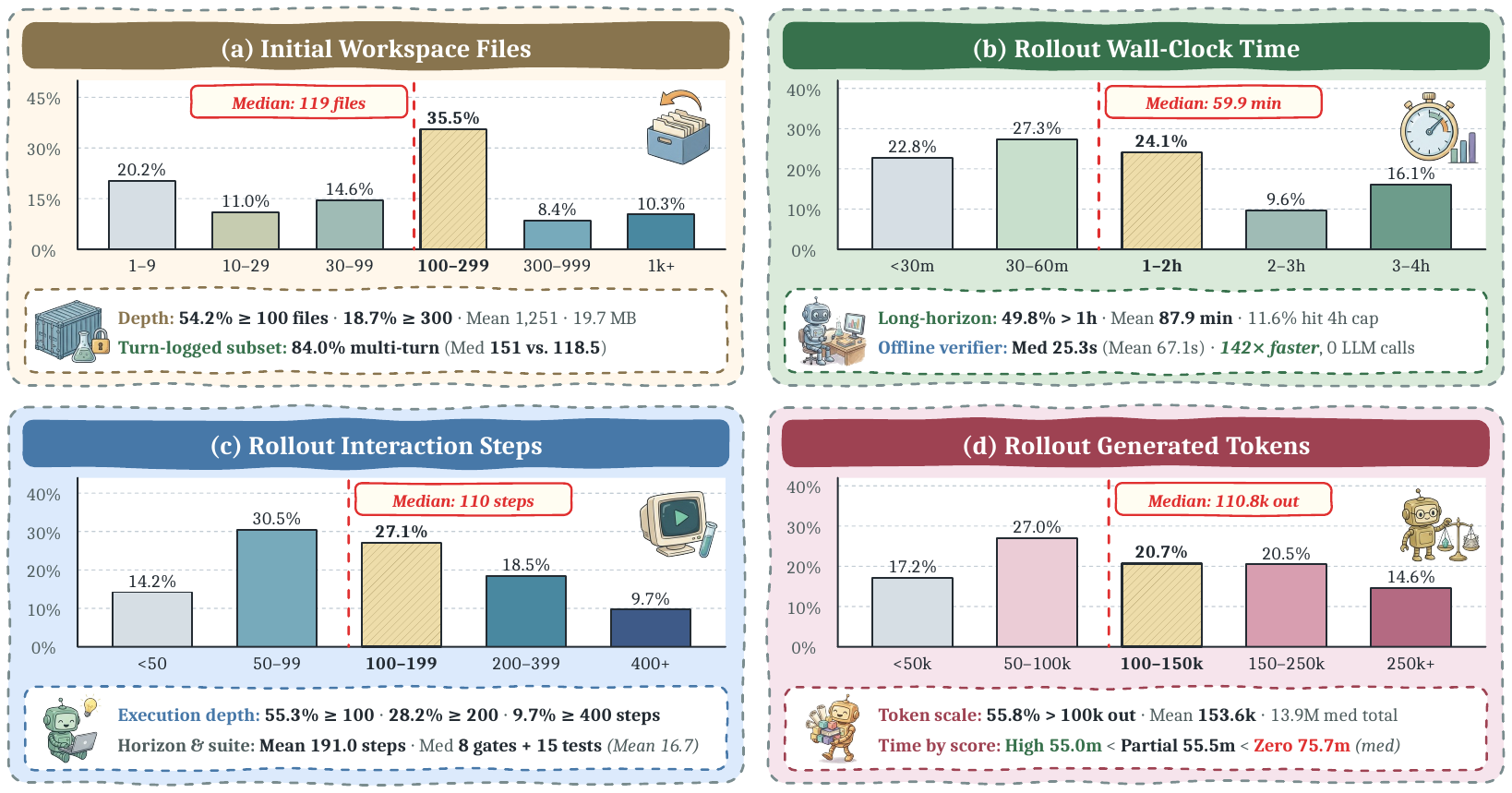}
    \caption{\textbf{Distributional profiles of constructed \code{hard}-graded environments and offline rollouts.} (a)~Initial workspace files ($|\Winit|$, excl.\ \code{Dockerfile}); 19.7~MB median (140.5~MB mean); ``Med 151 vs.\ 118.5'' compares multi- vs.\ single-turn traces on the turn-logged subset. (b)~Rollout duration (59.9~min median; 11.6\% capped at 4~h in the 16.1\% \textsf{3--4h} bin; adjacent \textsf{1--2h} bin hatched). (c)~Rollout steps (``Mean 16.7'' = scored assertions $|\mathcal{C}|$, median 15). (d)~Generated tokens and runtime medians by score (\Cref{tab:env_rollout_stats}).}
    \label{fig:env_stats}
\end{figure}

We report distributional profiles across our constructed \code{hard}-graded environment set and its scored offline rollouts under a uniform model--harness configuration (\Cref{fig:env_stats,tab:env_rollout_stats}), excluding early pre-calibration pilot batches and essay-skewed outlier runs; source turn and token counts come from the turn-logged subset preserving raw metadata, and we report medians alongside means since rollout length reflects both task difficulty and the evaluation harness.

\mypara{Rewound Workspaces Preserve Deep Multi-File, Multi-Turn Context.}
Pre-task workspaces $\Winit$ (\Cref{fig:env_stats}a, \Cref{tab:env_rollout_stats}) contain a median of 119 files and 19.7~MB (means 1,251.4 files and 140.5~MB; $10.5\times$ and $7.1\times$ skew driven by the 10.3\% of workspaces with $\ge 1{,}000$ files).
Over half (54.2\%) hold $\ge 100$ files and 18.7\% hold $\ge 300$, reflecting pinned repositories, datasets, and runtime assets restored via Stage~II bounded completion alongside verbatim pre-task files.
On the turn-logged subset (median 146 files, mean 159.6k source tokens), 84.0\% of environments originate from multi-turn sessions averaging 11.5 user turns, with multi-turn workspaces deeper than single-turn ones (median 151 vs.\ 118.5 files; the larger 146 vs.\ 119 median may partly reflect subset composition).
Across the full profiled set (mean 90.1 source tool calls), Stage~II distills each session into a frozen query (mean 6,126 characters, 12.5 blueprint requirements) paired in Stage~III with a deterministic suite averaging 9.1 gates (median 8) and 16.7 scored assertions (median 15).

\begin{table}[!t]
\centering
\caption{\textbf{Mean statistics of profiled \code{hard}-graded environments and offline rollouts.} Uniform model--harness setup ($|\Winit|$ excludes \code{Dockerfile}); medians and skew appear in \Cref{fig:env_stats}. $^\dagger$~Turn-logged subset.}
\label{tab:env_rollout_stats}
\begin{adjustbox}{max width=\textwidth}
\footnotesize
\setlength{\tabcolsep}{4.5pt}
\renewcommand{\arraystretch}{0.92}
\begin{tabular}{@{}lr@{\hspace{0.7em}}c@{\hspace{0.7em}}lr@{\hspace{0.7em}}c@{\hspace{0.7em}}lr@{}}
\toprule
\multicolumn{2}{c}{\textbf{Source Trajectory \& Spec.}} & & \multicolumn{2}{c}{\textbf{Constructed Env. (Stages~II--III)}} & & \multicolumn{2}{c}{\textbf{Offline Rollout \& Verifier}} \\
\cmidrule{1-2}\cmidrule{4-5}\cmidrule{7-8}
\textbf{Metric} & \textbf{Mean} & & \textbf{Metric} & \textbf{Mean} & & \textbf{Metric} & \textbf{Mean} \\
\midrule
Trajectory length (k tokens)$^\dagger$ & 159.6 & & Init.\ workspace files ($|\Winit|$) & 1,251.4 & & Rollout wall-clock time (min) & 87.9 \\
Tool calls & 90.1 & & Init.\ workspace size (MB) & 140.5 & & Rollout interaction steps & 191.0 \\
User turns ($|\tau_u|$)$^\dagger$ & 11.5 & & Blueprint requirements & 12.5 & & Rollout output tokens (k) & 153.6 \\
Frozen query ($|q|$, chars) & 6,126 & & Verifier gates ($|\mathcal{G}_{\mathrm{pre}} \cup \mathcal{G}_{\mathrm{del}}|$) & 9.1 & & Rollout total tokens (M) & 27.22 \\
& & & Scored assertions ($|\mathcal{C}|$) & 16.7 & & Offline verifier time (s) & 67.1 \\
\bottomrule
\end{tabular}
\end{adjustbox}
\end{table}

\mypara{Hour-Scale Offline Rollouts Pair with Fast Deterministic Grading.}
Offline rollouts (\Cref{fig:env_stats}b--d) reach a median wall-clock duration of 59.9~min (mean 87.9~min), with 49.8\% exceeding 1~h and 11.6\% capped at the 4~h timeout (inside the 16.1\% \textsf{3--4h} bin), making mean durations lower bounds.
Interaction depth and token usage scale in step: median 110 steps (mean 191.0; 55.3\% $\ge 100$), 110.8k output tokens (mean 153.6k; 55.8\% $> 100\text{k}$), and 13.9M median (27.22M mean) total context tokens.
Grouping runtime by verifier score (\Cref{fig:env_stats}d) shows similar medians for High ($v \ge 0.8$: median 55.0~min, mean 75.3~min) and Partial ($0 < v < 0.8$: median 55.5~min, mean 88.0~min) outcomes versus longer Zero-score runs ($v = 0$: median 75.7~min, mean 110.9~min), arguing against immediate startup crashes and reflecting sustained unsuccessful debugging, 4~h timeout truncation, or deliverable-gate zeroing (\Cref{eq:score}).
Meanwhile, zero-LLM deterministic verification completes in 25.3~s median (67.1~s mean), over $142\times$ faster than median rollout execution ($79\times$ by mean).

\begin{insightbox}{Takeaway}
Constructed \code{hard} environments pair multi-file, largely multi-turn workspaces (median 119 files; 84.0\% multi-turn on the turn-logged subset) with hour-scale rollouts (59.9~min median; 11.6\% hitting the 4~h cap), while deterministic grading runs in 25.3~s median ($>142\times$ faster, zero LLM calls).
\end{insightbox}

\subsection{End-to-End Multi-Turn Case Study: Viral Genome Completeness}
\label{sec:case_study}

\begin{figure}[!t]
    \centering
    \includegraphics[width=\textwidth]{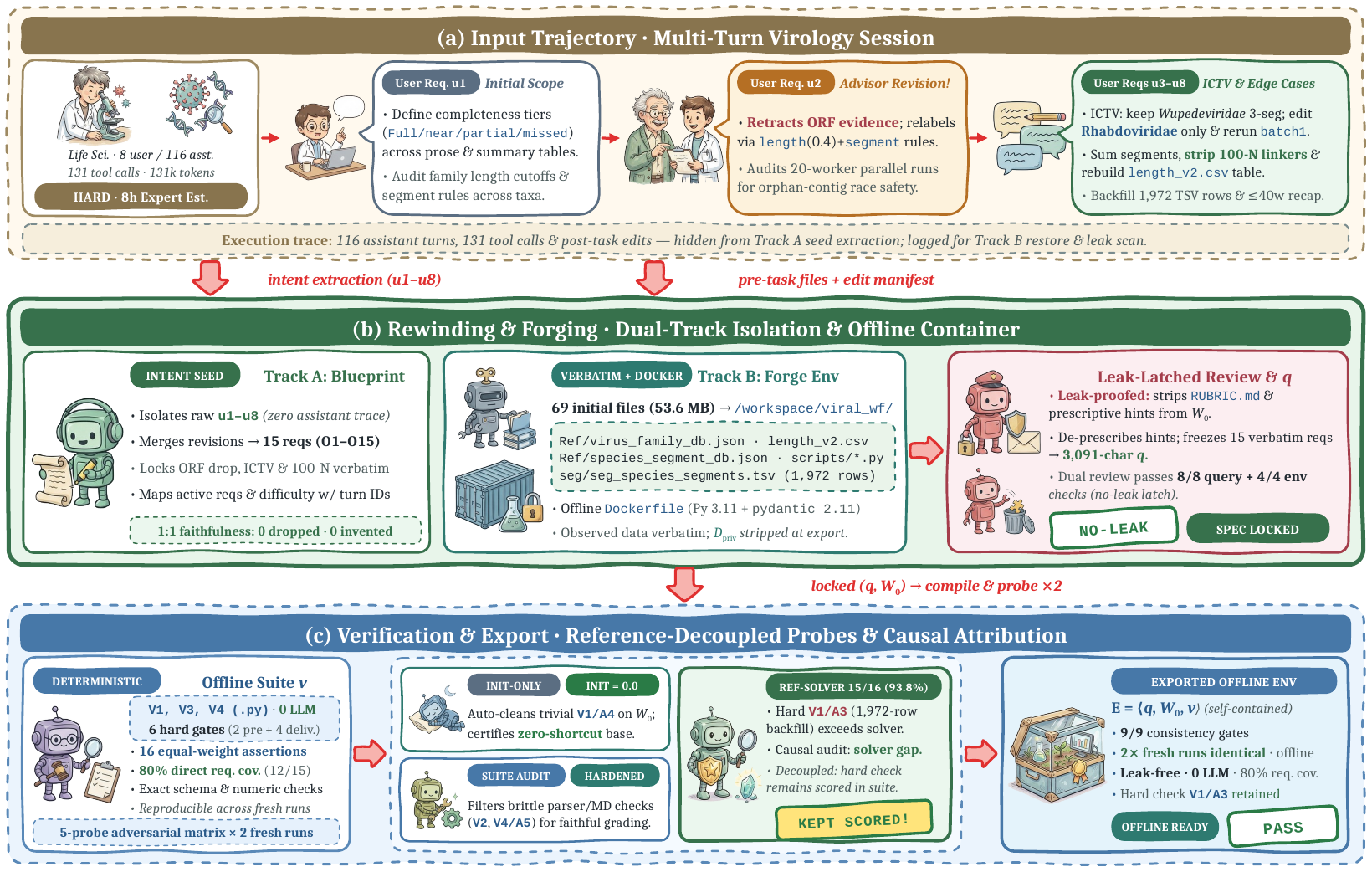}
    \caption{\textbf{Multi-turn walkthrough on RNA-virus genome completeness.} (a)~8-user-turn \code{hard} virology trace with retractions and edge cases. (b)~Stage~II isolates user intent, forges an offline container, and strips leaked \code{RUBRIC.md} and hints. (c)~Stage~III hardens 6 gates and 16 assertions, keeping \code{V1/A3} (\code{partial\_coverage}).}
    \label{fig:case_study}
\end{figure}

\Cref{fig:case_study} walks through a benign computational virology session across Stages~I--III (a complementary single-user-turn crystallography walkthrough appears in \Cref{app:case}; both are qualitative \code{partial\_coverage} walkthroughs).

\mypara{(a) Evolving Multi-Turn Research Intent.}
The input is an 8-user-turn virology session (116 assistant turns, 131 tool calls, 131k tokens; graded \code{hard}).
After initial completeness-tier rules (\code{u1}), an advisor retracts open-reading-frame (ORF) evidence and adds parallel-run concurrency constraints (\code{u2}); an International Committee on Taxonomy of Viruses (ICTV) citation restricts family-database edits strictly to \emph{Rhabdoviridae} (\code{u3}); and turns \code{u4}--\code{u8} add domain edge cases including stripping 100-\code{N} ambiguous-nucleotide linkers and backfilling missing rows in a segmented-species table.

\mypara{(b) Dual-Track Rewinding and Leak-Latched Forging.}
Reading only \code{u1}--\code{u8}, Track~A extracts 15 verbatim seed requirements ($\Oset$: \code{O1}--\code{O15}) under automatic zero-drop, zero-invention checks, preserving every retraction without exposure to the 116 assistant turns.
In parallel, Track~B restores observed pre-task files to forge an offline container holding 69 initial files (53.6~MB) while isolating hidden context in $\mathcal{D}_{\mathrm{priv}}$ (stripped at export).
Dual review catches and strips a leaked \code{RUBRIC.md} and prescriptive hints, then passes 8/8 query and 4/4 environment checks to lock the 3,091-character query $q$ under the no-leak latch.

\mypara{(c) Reference-Decoupled Verification and Export.}
Stage~III runs the five-probe matrix twice offline, removing a trivial initial-state check (\code{V1/A4}) and brittle parser checks (script \code{V2}, assertion \code{V4/A5}) to leave three scripts (\code{V1}, \code{V3}, \code{V4}) with 6 verifier gates, 16 scored assertions ($12/15 = 80.0\%$ direct requirement coverage), and \code{Init-only} $= 0.0$.
On this suite, \code{Ref-solver} passes 15/16 (93.8\%) but misses \code{V1/A3} (full 1,972-row segmented-species backfill).
Whereas single-teacher or single-oracle all-pass pipelines such as Terminal-Universe~\citep{wu2026terminaluniverse} and TerminalWorld~\citep{chu2026terminalworld} would prune \code{V1/A3} or drop the task, causal attribution diagnoses a solver shortfall, keeps \code{V1/A3} scored, and clears all nine release conditions for \code{partial\_coverage} export (\Cref{app:verification}), logging the three indirectly covered requirements.

\section{Conclusion}
\label{sec:conclusion}

In this work, we introduced \ourmethod, a scalable framework for faithful scientific trajectory rewinding that converts recorded research sessions into self-contained, deterministically verifiable offline environments.
By combining taxonomic precision-first sifting, dual-track isolated workspace rewinding with bounded offline completion, and reference-decoupled deterministic verification, \ourmethod preserves authentic empirical artifacts and verbatim researcher intent without capping task difficulty by any single reference solver.
Across corpus-scale curation audits, distributional profiling of constructed environments, and end-to-end multi-turn case studies, our results demonstrate that recorded research workflows can be reliably transformed into rigorous workspaces ready for both scientific evaluation and post-training.
Together, these results establish trajectory rewinding as a practical foundation for scaling verifiable scientific environments directly from authentic research practice.

\bibliographystyle{unsrtnat}
\bibliography{references}

\appendix
\crefalias{section}{appendix}
\crefalias{subsection}{appendix}

\section{Scientific Discipline Taxonomy and Activity Breakdown}
\label{app:taxonomy}

This appendix reports the Stage~I curation funnel (\Cref{tab:funnel}), primary-discipline distribution (\Cref{tab:l1_breakdown}), research-activity breakdown (\Cref{tab:activities}), all 56 core subdisciplines (\Cref{tab:56_taxonomy}), and the 22 scarcest subdisciplines yielding $<\!100$ \code{hard} hits (\Cref{tab:scarce}).
Within 1,188,450 deduplicated scientific traces, 83 fail activity tagging and 2,757 fail or skip difficulty grading, leaving 1,185,610 validly graded traces: 397,602 \code{hard}, 783,339 \code{not\_hard} (1,180,941 binary-labeled in \Cref{fig:corpus}c), and 4,669 \code{undeterminable}.
Among core activities (\Cref{tab:activities}), \code{hard} volume peaks in implementation (299.3k), synthesis \& writing (221.0k, reflecting multi-activity sessions with final write-ups; drafting-only traces are vetoed by $\mathcal{U}_{\mathrm{veto}}$), and result analysis (153.0k, highest \code{hard} rate at 40.88\%), while research discovery is sparsest (20.1k).

\begin{table}[!ht]
\centering
\caption{\textbf{Stage~I curation funnel across 570.2M trajectories.} ``Validly Graded'' excludes 2,840 upstream skips (83 activity, 2,757 grading); Stage~5 retention (33.54\%) uses the 1,185,610 validly graded denominator.}
\label{tab:funnel}
\begin{adjustbox}{max width=\textwidth}
\footnotesize
\renewcommand{\arraystretch}{0.95}
\begin{tabular}{llrrr}
\toprule
\textbf{Curation Stage} & \textbf{Selection Criterion} & \textbf{Trajectories} & \textbf{Stage Ret.} & \textbf{Cum.\ Share} \\
\midrule
0.\ Normalized Corpus & All normalized agent trajectories & 570,195,885 & 100.00\% & 100.00\% \\
1.\ Long-Horizon Filter & $\ge 50\text{k}$ tokens, $\ge 20$ tool calls, $\ge 20$ rounds & 15,271,920 & 2.68\% & 2.68\% \\
2.\ Scientific Taxonomy & Matches 8-discipline, 56-subdiscipline taxonomy & 2,901,190 & 19.00\% & 0.51\% \\
3.\ Two-Level Deduplication & Session- and request-level deduplication & 1,188,450 & 40.96\% & 0.21\% \\
4.\ Validly Graded & Completes activity tagging and difficulty grading & 1,185,610 & 99.76\% & 0.21\% \\
\midrule
\rowcolor{ourrow}
\textbf{5.\ Graded \texttt{\footnotesize hard} Pool} & Precision-first difficulty grader (\code{hard}) & \textbf{397,602} & \textbf{33.54\%} & \textbf{0.07\%} \\
\bottomrule
\end{tabular}
\end{adjustbox}
\end{table}

\begin{table}[!ht]
\centering
\caption{\textbf{Primary-discipline breakdown across 1,185,610 validly graded trajectories.} Multi-label subdiscipline hits (avg.\ 1.02/trace; 1,205,797 total, 400,748 \code{hard}); Category~9 (\textit{Other}) collects out-of-taxonomy hits.}
\label{tab:l1_breakdown}
\begin{adjustbox}{max width=\textwidth}
\footnotesize
\renewcommand{\arraystretch}{0.94}
\begin{tabular}{lrrrrr}
\toprule
\textbf{Primary Discipline} & \textbf{Total Hits} & \textbf{Share of Total} & \textbf{Hard Hits} & \textbf{Hard Rate} & \textbf{Share of Hard} \\
\midrule
1.\ Mathematics \& Physics (7 subdisciplines) & 36,679 & 3.04\% & 11,378 & 31.02\% & 2.84\% \\
2.\ Chemistry (7 subdisciplines) & 15,780 & 1.31\% & 2,672 & 16.93\% & 0.67\% \\
3.\ Life Sciences (10 subdisciplines) & 29,823 & 2.47\% & 1,847 & 6.19\% & 0.46\% \\
4.\ Earth Sciences (5 subdisciplines) & 32,584 & 2.70\% & 1,780 & 5.46\% & 0.44\% \\
5.\ Engineering (5 subdisciplines) & 23,155 & 1.92\% & 2,040 & 8.81\% & 0.51\% \\
6.\ Materials Science (5 subdisciplines) & 9,096 & 0.75\% & 1,213 & 13.34\% & 0.30\% \\
7.\ Information Science (7 subdisciplines) & 1,017,532 & 84.39\% & 378,872 & 37.23\% & 94.54\% \\
\quad \textit{Cybersecurity} & \textit{791,506} & \textit{65.64\%} & \textit{342,137} & \textit{43.23\%} & \textit{85.37\%} \\
\quad \textit{Computer Science} & \textit{156,209} & \textit{12.95\%} & \textit{31,022} & \textit{19.86\%} & \textit{7.74\%} \\
\quad \textit{Other Info.\ Sci.\ subdisciplines} & \textit{69,817} & \textit{5.79\%} & \textit{5,713} & \textit{8.18\%} & \textit{1.43\%} \\
8.\ Medicine (10 subdisciplines) & 37,791 & 3.13\% & 742 & 1.96\% & 0.19\% \\
9.\ Other & 3,357 & 0.28\% & 204 & 6.08\% & 0.05\% \\
\midrule
\textit{Subtotal: 7 Non-Info.\ Sciences} & \textit{184,908} & \textit{15.33\%} & \textit{21,672} & \textit{11.72\%} & \textit{5.41\%} \\
\textbf{Total Subdiscipline Hits} & \textbf{1,205,797} & \textbf{100.00\%} & \textbf{400,748} & \textbf{33.24\%} & \textbf{100.00\%} \\
\bottomrule
\end{tabular}
\end{adjustbox}
\end{table}

\begin{table}[!ht]
\centering
\caption{\textbf{Research-activity distribution across 1,185,610 validly graded trajectories.} Covers six core activities plus residual \textit{Other / auxiliary}, deduplicated per activity within multi-activity traces.}
\label{tab:activities}
\footnotesize
\renewcommand{\arraystretch}{0.94}
\begin{tabular}{lrrr}
\toprule
\textbf{Research Activity} & \textbf{Total Trajectories} & \textbf{Hard Count} & \textbf{Hard Rate} \\
\midrule
Literature review & 164,131 & 46,624 & 28.41\% \\
Research discovery & 58,765 & 20,060 & 34.14\% \\
Method design & 213,332 & 69,041 & 32.36\% \\
Implementation & 798,517 & 299,287 & 37.48\% \\
Result analysis & 374,152 & 152,954 & 40.88\% \\
Synthesis \& writing & 644,368 & 220,952 & 34.29\% \\
\midrule
\textit{Other / auxiliary} & \textit{304,373} & \textit{110,393} & \textit{36.27\%} \\
\bottomrule
\end{tabular}
\end{table}

\begin{table}[!ht]
\centering
\caption{\textbf{Eight-discipline, 56-subdiscipline scientific taxonomy.} Counts in parentheses list core subdisciplines per discipline; out-of-taxonomy hits appear under \textit{9.\ Other} in \Cref{tab:l1_breakdown}.}
\label{tab:56_taxonomy}
\scriptsize
\renewcommand{\arraystretch}{0.95}
\begin{tabularx}{\textwidth}{@{}p{0.25\textwidth}>{\raggedright\arraybackslash}X@{}}
\toprule
\textbf{Primary Discipline} & \textbf{Core Subdisciplines} \\
\midrule
1.\ Mathematics \& Physics (7) & Mathematics; Mechanics; Astronomy; Theoretical Physics; Quantum Mechanics; Statistical Physics; High-Energy Physics. \\
2.\ Chemistry (7) & Physical Chemistry; Organic Chemistry; Analytical Chemistry; Electrochemistry; Chemical Engineering; Biochemistry; Inorganic Chemistry. \\
3.\ Life Sciences (10) & Molecular Biology; Cell Biology; Microbiology; Genetics; Neurobiology; Immunology; Biophysics; Synthetic Biology; Developmental Biology; Metabolic Biology. \\
4.\ Earth Sciences (5) & Geography; Atmospheric Science; Geology \& Geochemistry; Ocean Science; Geophysics \& Space Physics. \\
5.\ Engineering (5) & Energy \& Electrical Engineering; Mechanical Engineering; Hydraulic \& Ocean Engineering; Civil \& Structural Engineering; Mining \& Metallurgical Engineering. \\
6.\ Materials Science (5) & Metallic Materials; Inorganic Non-Metallic Materials; Organic Polymer Materials; 2D Materials; Biomaterials. \\
7.\ Information Science (7) & Computer Science; Cybersecurity; Automation; Electronics \& Information Systems; Software Engineering; Optics \& Optoelectronics; Semiconductor Science \& Devices. \\
8.\ Medicine (10) & Epidemiology; Clinical Diagnostics; Molecular Medicine; Pathology; Medicinal Chemistry; Internal Medicine; Radiology; Geriatrics \& Preventive Medicine; Obstetrics \& Gynecology; Critical Care Medicine. \\
\bottomrule
\end{tabularx}
\end{table}

\begin{table}[!ht]
\centering
\caption{\textbf{The 22 scarcest core subdisciplines ($<\!100$ \code{hard} hits in the validly graded corpus).} Ordered by ascending \code{hard} count; names match \Cref{tab:56_taxonomy}.}
\label{tab:scarce}
\scriptsize
\renewcommand{\arraystretch}{0.94}
\begin{adjustbox}{max width=\textwidth}
\begin{tabular}{@{}lrr@{\hspace{1.2em}}lrr@{}}
\toprule
\textbf{Subdiscipline} & \textbf{Hard / Total} & \textbf{Rate} & \textbf{Subdiscipline} & \textbf{Hard / Total} & \textbf{Rate} \\
\midrule
Developmental Biology & 6 / 630 & 0.95\% & Medicinal Chemistry & 51 / 4,302 & 1.19\% \\
Obstetrics \& Gynecology & 6 / 552 & 1.09\% & Geophysics \& Space Physics & 66 / 1,735 & 3.80\% \\
Inorganic Chemistry & 7 / 405 & 1.73\% & Analytical Chemistry & 67 / 1,491 & 4.49\% \\
Metabolic Biology & 7 / 565 & 1.24\% & Biomaterials & 67 / 573 & 11.69\% \\
Mining \& Metallurgical Engineering & 8 / 857 & 0.93\% & Geology \& Geochemistry & 69 / 2,618 & 2.64\% \\
Internal Medicine & 8 / 1,057 & 0.76\% & Biochemistry & 80 / 518 & 15.44\% \\
Critical Care Medicine & 8 / 292 & 2.74\% & Electrochemistry & 86 / 1,256 & 6.85\% \\
Geriatrics \& Preventive Medicine & 8 / 704 & 1.14\% & Hydraulic \& Ocean Engineering & 87 / 2,712 & 3.21\% \\
Immunology & 21 / 1,332 & 1.58\% & Chemical Engineering & 90 / 1,029 & 8.75\% \\
Pathology & 32 / 2,072 & 1.54\% & Ocean Science & 93 / 2,383 & 3.90\% \\
Radiology & 44 / 706 & 6.23\% & Synthetic Biology & 94 / 966 & 9.73\% \\
\bottomrule
\end{tabular}
\end{adjustbox}
\end{table}

\FloatBarrier
\section{Difficulty Grading Rubric and Deterministic Rules}
\label{app:grading}

\mypara{Hygiene Tags and Pre-Audit Screening.}
Stage~I hygiene tags record subagent fragments, host OS, external tool calls, benchmark canaries, credentials, and GPU-training dependence, while deduplication normalizes masked variable tokens across requests.
Before grading, the grader screens three structural artifacts: pure framework callbacks (marked \code{undeterminable}), continuation summaries (recovering the original goal), and blueprint-embedded prompts (capped \code{not\_hard}). Multi-topic sessions are scored on their single hardest request.

\mypara{Hyperparameters, Axes, and Band Gating.}
\Cref{tab:grading_hparams} lists the hyperparameters for \Cref{eq:diff_score}.
Domain expertise $d_E(\tau) \in \{0,\dots,3\}$ spans basic/introductory ($0$--$1$), specialist ($2$), and frontier ($3$); reasoning depth $d_R(\tau) \in \{0,\dots,3\}$ spans routine ($0$--$1$), multi-step ($2$), and deep/open-ended ($3$); effective core effort time $d_T(\tau) \in \{0,\dots,4\}$ spans Tier~0 ($<\!15\text{ min}$), Tier~1 ($15\text{ min}$--$1\text{ h}$), Tier~2 (1--4~h), Tier~3 (4~h--2~workdays), and Tier~4 ($>\!2\text{ workdays}$), excluding bulk reading, report/SOP/slide/workbook authoring, bounded template calculations, routine reruns, and passive wait times.
Each trace receives a non-empty source set $\mathcal{U}(\tau)$ split into four genuine sources $\mathcal{U}_{\mathrm{sub}}$ (\code{expertise}, \code{hidden\_reasoning}, \code{complex\_env}, \code{hard\_verify}) and six veto-only causes $\mathcal{U}_{\mathrm{veto}}$ (\code{volume}, \code{obscure\_fact}, \code{formatting}, \code{env\_external}, \code{assistant\_rework}, \code{simple\_sum}).
Binary and audit routing follows $\Gamma(\tau) = 1$, explicit axis floors $(\delta_E, \delta_T, \delta_R) = (2, 3, 2)$, and deterministic rules rather than scalar $S(\tau)$ alone: specialist candidates $(d_E = 2, d_T \ge 3, d_R \ge 2)$ must clear a three-question anti-false-positive audit (excluding document authoring, explicit-formula template exercises, and borderline 4--5~h estimates downgraded to Tier~2) even when $(2, 4, 3)$ reaches $S = 18.5 > \theta_{\mathrm{top}}$; frontier candidates $(d_E = 3, d_T \ge 3)$ qualify directly, whereas traces violating $d_T(\tau) \ge \delta_T$ (e.g., $(3, 1, 3)$ with $S = 15.5$) cannot qualify via $S(\tau)$ alone.

\begin{table}[!ht]
\centering
\caption{\textbf{Hyperparameters for the Stage~I veto-gated difficulty grader (\Cref{eq:diff_score}).} Binary/audit routing uses explicit axis floors $(\delta_E, \delta_T, \delta_R)$ and sequential rules; $S(\tau)$ calibrates within-band ordering.}
\label{tab:grading_hparams}
\footnotesize
\renewcommand{\arraystretch}{0.94}
\begin{tabularx}{\textwidth}{ll>{\raggedright\arraybackslash}X}
\toprule
\textbf{Symbol} & \textbf{Value} & \textbf{Role in Stage~I Difficulty Grading} \\
\midrule
$(w_E, w_T, w_R)$ & $(3.0,\; 2.0,\; 1.5)$ & Axis weights in \Cref{eq:diff_score} for expertise $d_E$, core time $d_T$, and reasoning $d_R$ \\
$\delta_E$ & $2$ (specialist) & Precision-first expertise floor in $\Gamma(\tau)$; $d_E(\tau) < \delta_E \Rightarrow \Gamma(\tau) = 0$ \\
$\delta_T$ & $3$ ($\ge 4\text{ h}$) & Core-effort time floor required for both specialist audit and frontier direct bands \\
$\delta_R$ & $2$ (multi-step) & Reasoning-depth floor for the specialist audit band and $\theta_{\mathrm{top}}$ reference corner \\
$\theta_{\mathrm{bdr}}$ & $15.0$ & Lower-corner reference score of the specialist audit band ($d_E = \delta_E, d_T \ge \delta_T, d_R \ge \delta_R$) \\
$\theta_{\mathrm{top}}$ & $18.0$ & Lower-corner reference score of the multi-step frontier band ($d_E = 3, d_T \ge \delta_T, d_R \ge \delta_R$) \\
\bottomrule
\end{tabularx}
\end{table}

\mypara{Deterministic Rule Checks.}
Given $(d_E, d_T, d_R)$, $\mathcal{U}(\tau)$, and four flags (abandoned query $a(\tau)$, heavy environment, hard verification, task-inherent friction), a sequential engine enforces consistency against the base rubric:
(1)~$a(\tau) = 1 \Rightarrow \code{not\_hard}$;
(2)~$d_T \le 1$ ($<\!1\text{ h}$) $\Rightarrow \code{not\_hard}$;
(3)~neither $d_E \ge 2$ nor $d_R = 3 \Rightarrow \code{not\_hard}$;
(4)~$\mathcal{U}(\tau) \subseteq \mathcal{U}_{\mathrm{veto}} \Rightarrow \code{not\_hard}$;
(5)~$d_T \ge 3$ ($\ge 4\text{ h}$) $\Rightarrow \code{hard}$;
(6)~for $d_T = 2$ (1--4~h), $\ge 2$ peak indicators among $d_E = 3$, $d_R = 3$, heavy environment, and hard verification $\Rightarrow \code{hard}$;
(7)~for $d_T = 2$, task-inherent friction $\Rightarrow \code{hard}$;
(8)~otherwise $\code{not\_hard}$.
On top of this base engine, the deployed precision-first grader tightens Rule~(3) to require $d_E \ge 2$ unconditionally ($\Gamma(\tau)$) and routes $(d_E = 2, d_T \ge 3, d_R \ge 2)$ through the three-question audit (downgrading rejected 4--5~h borderlines to $d_T = 2$), while frontier candidates $(d_E = 3, d_T \ge 3)$ qualify unless vetoed by Rules~(1) or~(4).
Because Rule~(5) promotes $d_T \ge 3$ once $d_E \ge 2$ and $\mathcal{U}_{\mathrm{sub}}$ pass while the audit targets $d_R \ge 2$, any corner trace $(d_E = 2, d_T \ge 3, d_R \le 1)$ resolves directly via Rule~(5); we preserve the deployed behavior in our audit and leave this edge case for future rule unification.

\mypara{Audit Protocol and Corpus Counts.}
In \Cref{tab:grader}, the 100-trace audit splits into 40 balanced dev items (two rounds of human calibration) and 60 unseen holdout items ($n_{\mathrm{hard}} = 11$, 88 \code{not\_hard}, 1 \code{undeterminable}).
Asymmetric cost is $\mathrm{Asym.} = 3\mathrm{FP} + \mathrm{FN} + 1.0\,\mathrm{miss\_und} + 1.5\,\mathrm{spur\_und} + 5.0\,\mathrm{parse\_err}$ ($\mathrm{spur\_und} = \mathrm{parse\_err} = 0$ for all variants; predicting gold \code{undeterminable} as \code{hard} incurs both $3\mathrm{FP}$ and $1.0\,\mathrm{miss\_und}$, giving $3{\times}31 + 1 + 1 = 95$ for Agentic Sage-S2.1-Flash, while predicting \code{not\_hard} incurs only $\mathrm{miss\_und} = 1$, giving $3{\times}12 + 4 + 1 = 41$ for Agentic DeepSeek-V4.1-Flash-1017).
In our boundary audit, 37 of 38 human-reviewed three-model disagreements sat on the 4~h boundary due to bulk reading or document authoring; \ourmethod Full achieves 98/100 (0/89~FP, 59/60 holdout, 100/100 zero rule conflicts).
Across all 1,180,941 binary-labeled traces, Tier~2 (1--4~h) holds 616,220 (52.18\%), Tier~3 (4~h--2~d) holds 378,623 (32.06\%), Tier~4 ($>\!2\text{ d}$) holds 19,027 (1.61\%), and deep reasoning ($d_R = 3$) holds 165,776 (14.04\%).
No net $d_T = 2$ upgrades occur under Rules~(6)--(7), while sequential rules downgrade 48 traces with $d_T \ge 3$, transitioning $378{,}623 + 19{,}027 = 397{,}650$ to the final 397,602 \code{hard} pool.

\section{Joint Qualification Conditions and Tiers}
\label{app:verification}

\mypara{Stage~II Operational Details and Dual Review.}
Track~A anchors every seed requirement in $\Oset$ to a turn index and programmatically verified verbatim quote, tracking every user turn in $\tau_u$ and routing troubleshooting hints into non-requirement context.
Track~B strips harness notices from $\tau_{\mathrm{exec}}$, writes observed pre-task files verbatim into $\Wbase$, and logs post-task edits in $\mathcal{M}_{\mathrm{post}}$.
Blueprint drafting enforces zero-drop, zero-invention checks (allowing atomic splitting, never linking retracted items), may perform build-time read-only public lookups, and passes automatic checks plus an isolated review ($\le 2$ revisions).
Container forging isolates hidden solver context in $\mathcal{D}_{\mathrm{priv}}$ (stripped at export) and probes $\Winit$ against $\mathcal{M}_{\mathrm{post}}$ for post-task artifacts or pipeline meta-words (exempting user-spoken terms).
Query polishing draws style exemplars from a discipline-first library while preserving all blueprint requirements 1:1 under the no-leak latch ($\le 1$ de-leak pass before \code{held\_red\_line}); unresolved faithfulness failures return \code{unverified}, while soft review notes are recorded in metadata.
Isolated dual review checks 8 query criteria (standalone clarity, completeness, seed faithfulness, \code{no\_leak}, no meta-talk, internal consistency, preserved difficulty, privacy) and 4 environment criteria (target work still pending, answer isolated from $\Winit$, solvability inside container, query--workspace alignment).

\mypara{Stage~III Probes, Repair, and Nine Release Conditions.}
Static checks reject broken scripts and isolated review flags shallow proxy assertions.
Each candidate verifier $v$ runs twice in fresh offline containers across the applicable subset $\mathcal{P}_{\mathrm{app}}$ of five probes, recording score map $\mathbf{m}$: \code{Init-only} (untouched $\Winit$, must $= 0$), \code{Base-only} (raw $\Wbase$ overlaid onto $\Winit$, must $< 1$; advisory partial score allowed to detect forging regressions or stripped partial work), \code{Ref-solver} (dossier-guided $s_{\mathrm{ref}}$, must $\ge 0.5$), \code{Entry-run} (pre-existing entry script run untouched, must $< 1$), and \code{File-copy} (format-compatible starter file copied to output, must $< 1$; requiring $< 1.0$ avoids false rejections on partial starter code while leaving high non-full shortcut scores as a known trade-off).
Within $\le 2$ test repairs and $\le 1$ solver rework, causal attribution prunes trivial/brittle checks, repairs or prunes test/environment faults, keeps solver shortfalls or ambiguous misses scored, and ranks candidate versions by \code{Init-only} $= 0$, fewest defects, and highest retained coverage.
Hard execution or probe failures (crashes, non-determinism, applicable \code{Entry-run}/\code{File-copy} $= 1.0$, or unrecovered \code{Init-only} $> 0$ / \code{Ref-solver} $< 0.5$) return \code{failed}.
Otherwise, Stage~III checks nine release conditions over $\Wbase$, the container release, $q$, and $v$:
(1)~\code{tests\_frozen\_and\_bound} (frozen, version-bound consistency across $q$, container, and $\Wbase$);
(2)~\code{initial\_state\_zero} (\code{Init-only} $= 0.0$ across both runs);
(3)~\code{base\_state\_not\_full} (\code{Base-only} $< 1.0$, partial scores logged as advisory notes);
(4)~\code{test\_tried\_on\_real\_work} ($s_{\mathrm{ref}}$ passes $\ge \alpha_{\mathrm{ref}} = 0.5$);
(5)~\code{no\_open\_red\_line} (no unresolved isolation, already-done, credential, or meta-word red line);
(6)~\code{design\_tested} ($\mathrm{cov}_{\mathrm{req}}, \mathrm{cov}_{\mathrm{diff}} \ge \gamma = 60\%$);
(7)~\code{reference\_valid} ($s_{\mathrm{ref}}$ not flagged invalid);
(8)~\code{query\_no\_leak} ($q$ passed \code{no\_leak} under the latch); and
(9)~\code{reference\_complete\_artifacts} (all non-cache $s_{\mathrm{ref}}$ artifacts captured without truncation).
Open red lines halt as \code{held\_red\_line}; unmet conditions or exhausted rollbacks return \code{unverified}; passing bundles export as \code{qualified} (100\% coverage, no notes), \code{qualified\_with\_notes} (100\% coverage with advisory/soft notes or solver gaps), or \code{partial\_coverage} ($\ge 60\%$ coverage, uncovered requirement IDs recorded in metadata).

\begingroup
\SetAlgoCaptionSeparator{~$\vert$~}
\SetAlCapFnt{\small\normalfont}
\SetAlCapNameFnt{\small\bfseries}
\begin{algorithm}[!t]
\caption{Per-Trajectory Rewinding and Decoupled Verification (Stages~II--III)}
\label{alg:scirewind}
\footnotesize
\KwIn{Curated scientific trajectory $\tau = (\tau_u, \tau_{\mathrm{exec}})$; coverage floor $\gamma = 0.6$; ref.\ floor $\alpha_{\mathrm{ref}} = 0.5$.}
\KwOut{Qualified environment bundle $\Env = \langle q, \Winit, v \rangle$ or blocked status.}
\tcc{Stage II: Dual-track isolated initialization and offline forging}
$\Oset \leftarrow \textsc{ExtractSeed}(\tau_u)$ \tcp*{Track A: user turns only; verbatim quotes \& turn coverage}
$\Wbase, \mathcal{M}_{\mathrm{post}} \leftarrow \textsc{DeterministicRestore}(\tau_{\mathrm{exec}})$ \tcp*{Track B: rule-based; strip notices}
\For{$\mathrm{gen} \in \{1, 2\}$}{
    $\mathcal{B} \leftarrow \textsc{DraftBlueprint}(\Oset, \Wbase)$ \tcp*{zero-drop/zero-invention spec; mech.\ + review}
    \lIf{mechanical faithfulness check fails}{\Return~\textnormal{\code{unverified}}}
    $\Winit, \mathcal{D}_{\mathrm{priv}} \leftarrow \textsc{ForgeAndProbe}(\mathcal{B}, \Wbase, \mathcal{M}_{\mathrm{post}}, \tau_{\mathrm{exec}})$ \tcp*{bounded completion; offline image}
    $q, \mathrm{red\_line} \leftarrow \textsc{FinalizeAndReview}(\mathcal{B}, \Winit)$ \tcp*{freeze $q$; 8+4 reviews; no-leak latch}
    \lIf{$\mathrm{red\_line}$}{\Return~\textnormal{\code{held\_red\_line}}}
    \tcc{Stage III: Reference-decoupled verification}
    $v \leftarrow \textsc{AuthorLayeredVerifier}(q, \mathcal{B}, \Winit)$;\quad $s_{\mathrm{ref}} \leftarrow \textsc{SolveRef}(q, \Winit, \mathcal{D}_{\mathrm{priv}})$\;
    $\mathcal{P}_{\mathrm{app}} \leftarrow \textsc{ApplicableProbes}(\Winit, \Wbase, s_{\mathrm{ref}})$ \tcp*{applicable subset of 5 adversarial probes}
    $\mathbf{m}, \mathrm{ok} \leftarrow \textsc{RunMatrixTwice}(v, \mathcal{P}_{\mathrm{app}}, \Winit, \Wbase, s_{\mathrm{ref}})$ \tcp*{2$\times$ offline runs; check determinism}
    $\mathcal{H} \leftarrow \{(v, s_{\mathrm{ref}}, \mathbf{m}, \mathrm{ok})\}$ \tcp*{track verified candidate tuples}
    \For{$r \leftarrow 1$ \KwTo $2$}{
        \lIf{$\mathrm{ok}$ \textbf{and} no repairable probe or test/env fault}{\textbf{break}}
        $v, s_{\mathrm{ref}} \leftarrow \textsc{CausalAttributionAndFix}(v, s_{\mathrm{ref}}, \mathbf{m})$ \tcp*{fix faults; keep gaps ($\le 1$ rework)}
        $\mathbf{m}, \mathrm{ok} \leftarrow \textsc{RunMatrixTwice}(v, \mathcal{P}_{\mathrm{app}}, \Winit, \Wbase, s_{\mathrm{ref}})$ \tcp*{re-verify after every mutation}
        $\mathcal{H} \leftarrow \mathcal{H} \cup \{(v, s_{\mathrm{ref}}, \mathbf{m}, \mathrm{ok})\}$\;
    }
    $(v, s_{\mathrm{ref}}, \mathbf{m}, \mathrm{ok}) \leftarrow \textsc{SelectBestCandidate}(\mathcal{H})$ \tcp*{rank by Init-only $= 0$, faults, cov.}
    \If{\textbf{not} $\mathrm{ok}$ \textbf{or} $\mathbf{m}[\textnormal{\code{Init-only}}] > 0$ \textbf{or} $\mathbf{m}[\textnormal{\code{Ref-solver}}] < \alpha_{\mathrm{ref}}$ \textbf{or} $\exists p \in \mathcal{P}_{\mathrm{app}} \cap \{\textnormal{\code{Entry-run}}, \textnormal{\code{File-copy}}\}:\, \mathbf{m}[p] = 1$}{
        \Return~\code{failed} \tcp*{unrecovered exec., determinism, shortcut, or ref-floor fail}
    }
    \If{$\min\bigl(\mathrm{cov}_{\mathrm{req}}(v),\, \mathrm{cov}_{\mathrm{diff}}(v)\bigr) < \gamma$}{
        \textbf{continue} \tcp*{1$\times$ rollback on $\mathrm{gen}=1$; exits loop on $\mathrm{gen}=2$}
    }
    \Return~\textsc{JointQualifyAndExport}$(q, \Wbase, \Winit, \mathcal{B}, v, s_{\mathrm{ref}}, \mathbf{m})$ \tcp*{9 release conditions}
}
\Return~\code{unverified} \tcp*{exhausted coverage rollback}
\end{algorithm}
\endgroup

\section{Single-User-Turn Walkthrough: HOF Crystallographic Topology}
\label{app:case}

Complementing \Cref{sec:case_study}, we summarize a single-user-turn (22 total turns, 25 tool calls) hydrogen-bonded organic framework (HOF) crystallography task (\Cref{fig:framework}).
From one main user turn (turn~1; automated continuation turn~2 adds zero requirements), the researcher supplies seven Crystallographic Information Files (\code{HOF-1.cif}--\code{HOF-7.cif}) and two JSON files (\code{criteria.json}, \code{covalent\_radii.json}), requesting a Python-standard-library script reporting nine topological descriptors per structure (unique atom sites, symmetry operators, molecules per cell, intermolecular hydrogen bonds, node/linker/guest counts, Smith-normal-form interpenetration cross-checked in real space, and mean internodal distance).
The deposited files contain real irregularities (parenthesized uncertainties, near-coincident duplicate sites, fractional coordinates outside $[0, 1)$, a \code{P~1} symbol paired with multiple symmetry operators, and a borderline $1.805\,\text{\AA}$ C--C contact inside the $1.824\,\text{\AA}$ threshold in \code{HOF-5} and \code{HOF-7}) that \emph{a priori} LLM synthesis would distort.

Track~A isolates 17 verbatim user requirements ($\Oset$).
In the pre-stripper run shown in \Cref{fig:framework}, Track~B recovered six CIFs and both JSONs verbatim (36,915 characters) into $\Wbase$ while excluding the agent's script and output; \code{HOF-3.cif} carried an appended harness notice and was recovered via Stage~II bounded completion from $\tau_{\mathrm{exec}}$ to exact length (4,100 bytes, 77 lines; cell volume $2{,}178.1\,\text{\AA}^{\,3}$, two symmetry operators, two benzene guests), directly motivating the notice stripper now embedded in Track~B.
Blueprint $\mathcal{B}$ maps the 17 seed items into 18 requirements and 6 difficulty points under zero-drop, zero-invention checks, and finalization locks a 6,916-character query $q$ passing 8/8 query and 4/4 environment checks on pass~1.
Stage~III compiles three Python verifier scripts with 3 verifier gates and 16 equal-weight assertions (5 field/schema, 9 descriptor, and 2 standard-library checks; this illustrates the uniform-weight granularity trade-off in \Cref{sec:stage3}, with revision~2 replacing an overly strict handwritten stdlib allowlist with the container's runtime list).
Across duplicate offline runs, \code{Init-only} and \code{Base-only} score $0$, while \code{Ref-solver} scores $16/16$ in $\sim\!1.4\text{ s}$ (\code{Entry-run} and \code{File-copy} do not apply).
With 7 procedural requirements indirectly verified, the bundle clears the 60\% floors ($11/18 = 61\%$ requirements, $5/6 = 83\%$ difficulty points) and all nine release conditions, exporting under \code{partial\_coverage} with uncovered IDs logged in metadata.

\section{Extension: Offline Mocking for External-Tool Trajectories}
\label{app:mock}

While GPU workloads are filtered by Stage~I hygiene tags (\Cref{sec:stage1,app:grading}), many scientific sessions also call external services (web search, literature APIs, or domain MCP tools) that are unavailable offline.
As an optional architectural extension spanning Stages~I--III, we introduce a trajectory-seeded tool-mocking layer:
\begin{itemize}[leftmargin=1.6em,itemsep=0.5pt,topsep=1.5pt]
    \item \textbf{Stage~I (Tool Classification).} A versioned classifier separates local terminal primitives from external services without collapsing unknown tools into local ones.
    \item \textbf{Stage~II (Offline Mock Packaging).} External services are grouped into reusable mock packages with deterministic format profiles and trajectory-seeded fixtures injected into the offline container.
    \item \textbf{Stage~III (Schema-Valid Replay and Scope).} Verification runs deterministic schema-valid replay offline; answering novel out-of-distribution open-web queries under alternative strategies remains a limitation of static fixtures.
\end{itemize}

\end{document}